\documentclass[aps,prb,reprint,superscriptaddress,amsmath,amssymb,floatfix]{revtex4-2}
\usepackage[T1]{fontenc}
\usepackage{lmodern}
\usepackage{microtype}
\usepackage{graphicx}
\usepackage{bm}
\usepackage{booktabs}
\usepackage{array}[=2016-10-06]
\usepackage{multirow}
\usepackage{xcolor}
\usepackage[hidelinks]{hyperref}
\NewDocumentCommand{\multirowhead}{O{2} O{\numexpr#1-1\relax} m}{\multirow{#1}{*}[-\dimexpr(\aboverulesep+\belowrulesep+\cmidrulewidth)*(#2)/2\relax]{#3}}
\hypersetup{pdfauthor=Ruidong Zhou,pdftitle=Benchmarking quasiparticle self-consistent GW for the optical response of elemental metals}

\begin{document}

\title{Benchmarking quasiparticle self-consistent \texorpdfstring{$\bm{GW}$}{GW} for the optical response of elemental metals}

\author{Ruidong Zhou}
\email[Contact author: ]{ruidong.zhou@materials.ox.ac.uk}
\affiliation{Department of Materials, University of Oxford, Oxford OX1 3PH, United Kingdom}
\author{Jerome Jackson}
\affiliation{Scientific Computing Department, STFC Daresbury Laboratory, Warrington WA4 4AD, United Kingdom}
\author{Roger C. Reed}
\affiliation{Department of Materials, University of Oxford, Oxford OX1 3PH, United Kingdom}
\author{Jonathan R. Yates}
\affiliation{Department of Materials, University of Oxford, Oxford OX1 3PH, United Kingdom}

\date{December 9, 2026}

\begin{abstract}
The optical response of metals is determined by the spectrum of electronic states---the quasiparticle band structure---and the quality of the description of the optical properties depends upon accurately describing these bands. We benchmark semilocal density-functional theory (DFT) and the quasiparticle self-consistent $GW$ (QS$GW$) approximation of many-body perturbation theory against experiment for the dielectric functions and reflectivities of 15 elemental metals, spanning simple $sp$, noble, and transition metals including ferromagnetic Fe and Ni, and for the colors of the noble metals, within the random-phase approximation for the dielectric function and with \textit{ab initio} plasma frequencies and quasiparticle widths. QS$GW$ corrects the errors that originate from band positions: the downward shift of the occupied $d$ bands reduces the visible reflectivity error of Ag and Au seven- to thirtyfold and the color difference of Au from experiment from $\Delta E^*_{ab}=35$ to 2.1. Where semilocal DFT already reproduces the visible reflectivity, QS$GW$ changes it little. For the metals with $d$ bands at the Fermi level, the QS$GW$ quasiparticle widths are too small to reproduce the measured spectra. Together with an interband absorption that exceeds experiment by up to around 40\% for most noble and transition metals, these results suggest vertex corrections and scattering processes beyond $GW$ as the main missing physics for quantitative calculations of the optical properties of metals.
\end{abstract}

\maketitle

\section{Introduction}
\label{intro}
The optical response of metals is important in a wide range of applications, including plasmonics~\cite{west2010searching}, spectrally selective solar absorbers~\cite{dan2017solar}, transparent metallic electrodes~\cite{yun2017ultrathin}, and decorative metallic materials whose appearance is determined by visible reflectivity~\cite{cretu1999coloured,keast2011role}. Although these applications operate over different spectral ranges, they all depend on how a metal reflects, absorbs or transmits electromagnetic radiation, as described by its frequency-dependent complex dielectric function $\varepsilon(\omega)$. Accurate calculation of $\varepsilon(\omega)$ is therefore important for the quantitative prediction of metallic optical properties.

The dielectric response is intrinsically linked to the underlying electronic structure. Its interband component depends on the energies and wavefunctions of occupied and unoccupied states and the optical matrix elements between them, while the intraband response depends on the electronic structure at the Fermi surface. Consequently, even relatively small changes in band energies or dispersions can alter the energies and strengths of optical transitions and hence the calculated optical features. Optical spectra are thus highly sensitive to errors in the calculated band structure.

Semilocal density-functional theory (DFT), combined with an independent-particle or random-phase treatment of the dielectric response, has long provided the standard first-principles description of metallic optics. Systematic first-principles calculations of the optical properties of elemental metals have been reported since the 1980s~\cite{maksimov1988first,werner2009optical}. These methods were later applied to ordered intermetallic compounds and alloys~\cite{blaber2009optical,keast2014first}, while Prandini \textit{et al.}\ extended their application to disordered solid solutions using special quasirandom structures and to heterogeneous alloys using effective-medium theory~\cite{prandini2019photorealistic}. These studies show that semilocal DFT generally reproduces the main optical features of metals, but with varying quantitative accuracy. In particular, the occupied $d$ states of the noble metals are placed too close to the Fermi level, shifting the onset of interband absorption to lower energies and, for Cu, Ag, and Au, displacing the visible reflectivity edge and calculated color~\cite{zhukov2001corrected,rangel2012band,prandini2019photorealistic}. More generally, $d$-band widths, exchange splittings, and hybridization between states of different chemical character introduce additional sources of error in transition metals, intermetallic compounds, and solid solutions~\cite{aryasetiawan1992self}. These errors in the Kohn--Sham band structure directly limit the accuracy of DFT optical spectra.

Many-body perturbation theory within the $GW$ approximation goes beyond the Kohn--Sham description by replacing the exchange-correlation potential with a nonlocal, energy-dependent quasiparticle self-energy~\cite{hedin1965new,onida2002electronic}. In the commonly used single-shot $G_0W_0$ approximation, the self-energy is evaluated from a fixed DFT reference. $G_0W_0$ substantially improves the quasiparticle band structure of Cu~\cite{marini2001quasiparticle}, while $GW$ corrections reproduce important features of the plasmon and reflectance spectra of Ag that are misplaced at the DFT level~\cite{marini2002first}. Single-shot corrections, however, can retain the errors of the starting electronic structure. For Au, Rangel \textit{et al.}\ found that $G_0W_0$ shifts the predominantly $sp$ bands by a few tenths of an eV while leaving the occupied $5d$ bands almost unchanged, so that the interband separation responsible for the color of gold remains underestimated~\cite{rangel2012band}.

Quasiparticle self-consistent $GW$ (QS$GW$) instead constructs an effective one-particle Hamiltonian self-consistently from the $GW$ self-energy, eliminating the DFT starting-point dependence of $G_0W_0$~\cite{van2006quasiparticle,kotani2007quasiparticle}. This self-consistency produces the missing downward shift of the occupied $5d$ bands of Au and increases the corresponding $5d$--$6sp$ transition energies~\cite{rangel2012band}. The high computational cost of QS$GW$ has historically limited its systematic application, although improved computational efficiency and greater computing power are making such calculations increasingly feasible~\cite{marzari2021electronic}. Existing QS$GW$ studies of metals have focused primarily on their quasiparticle electronic structure, including simple (alkali and alkaline earth) metals~\cite{friedrich2022quasiparticle} and the transition metals Fe and Ni~\cite{sponza2017self}. Applications of QS$GW$ to metallic optical responses remain scarce. Ke\c{c}ik calculated the dielectric function and reflectivity of Au using QS$GW$~\cite{keccik2013first}, but its application to a broader range of metallic systems has not been explored. Other $GW$-based approaches have avoided full quasiparticle self-consistency. Orhan and O'Regan treated ordered Au--Ag--Cu alloys using band-stretching operators fitted to $G_0W_0$ quasiparticle corrections~\cite{orhan2019plasmonic}, while Zhang and Kioupakis recently combined $GW$ quasiparticle corrections with direct and phonon-assisted optical processes to describe Ag, Au, and Cu~\cite{zhang2026optical}.

QS$GW$ has yet to be systematically benchmarked for the optical response of different classes of metals. Moreover, improved quasiparticle energies do not guarantee uniformly improved optical spectra: conventional QS$GW$ evaluates the screened interaction within the random-phase approximation (RPA) and neglects vertex corrections, which can lead to systematic underscreening in other classes of materials~\cite{cunningham2023qs}. Whether QS$GW$ improves the optical response of elemental metals must therefore be established before extending it to intermetallic compounds and solid solutions.

In this work, we benchmark semilocal DFT and QS$GW$ for the optical response of 15 elemental metals spanning simple $sp$, noble, and transition metals, including ferromagnetic Fe and Ni. For every metal, the dielectric function is evaluated within the same RPA framework, allowing differences in the calculated optical response to be traced directly to differences in the electronic structures. The resulting dielectric functions, reflectivities and, for noble metals, visible colors are compared with experimental measurements. We assess where QS$GW$ improves upon semilocal DFT across different classes of metals, and examine the sources of the remaining discrepancies with experiment.

\section{Computational methods}
\label{methods}
All calculations were performed with the \textsc{Questaal} all-electron full-potential linear muffin-tin orbital (FP-LMTO) code~\cite{pashov2020questaal}. The metals were modeled in their ambient-pressure structures (bcc Li, Na, K, Cs, V, Cr, and Fe; fcc Al, Cu, Ag, Au, Ni, Pd, and Pt; hcp Be) at the room-temperature experimental lattice parameters listed in Table~\ref{tab:parameters}. The crystal structures were obtained from the Crystallography Open Database~\cite{gravzulis2009crystallography,gravzulis2012crystallography}, with lattice parameters taken from Wyckoff~\cite{wyckoff1963crystal} for all metals except K~\cite{liu1986compression} and Cs~\cite{weir1971crystal}.

\subsection{Electronic structure}
\label{electronicstructure}
DFT calculations were performed with the Perdew--Burke--Ernzerhof (PBE) functional within the generalized-gradient approximation and a scalar-relativistic treatment~\cite{perdew1996generalized}. Fe and Ni were treated as collinear ferromagnets, and Cr as nonmagnetic, neglecting its spin-density wave. The FP-LMTO basis was generated automatically, and the envelope and augmentation angular-momentum cutoffs, $l_\mathrm{max}$ and $l_\mathrm{max}^\mathrm{a}$, were increased by one relative to the default unless convergence tests showed this to be unnecessary or detrimental. Local orbitals described the shallow semicore states (K $3p$, Cs $5s$ and $5p$, and V, Cr, and Fe $3p$) and the high-lying $d$ states of the transition and noble metals. Brillouin-zone integrations used the tetrahedron method~\cite{blochl1994improved}, and band structures were calculated along high-symmetry paths generated with the \textsc{sumo} package~\cite{ganose2018sumo}.

In QS$GW$, the exchange-correlation potential is replaced by a static, Hermitian, nonlocal potential constructed from the $GW$ self-energy $\Sigma(\omega)$~\cite{van2006quasiparticle,kotani2007quasiparticle},
\begin{equation}
V_{xc}^{\mathrm{QS}GW}=\frac{1}{2}\sum_{ij}\left|\psi_i\rangle\left\{\operatorname{Re}\left[\Sigma_{ij}(E_i)\right]+\operatorname{Re}\left[\Sigma_{ij}(E_j)\right]\right\}\langle \psi_j\right|,
\label{eq:qsgw}
\end{equation}
where $i$ and $j$ represent eigenstates of the effective one-particle Hamiltonian with quasiparticle energies $E_i$ and $E_j$, and $\operatorname{Re}$ denotes the Hermitian part. $G$ and the screened interaction $W$, evaluated within the RPA, were constructed from the eigenstates of this Hamiltonian, which was iterated until the root-mean-square change in $\Sigma$ fell below $10^{-5}$~Ry. $\Sigma$ was calculated on a $\Gamma$-centered mesh of $n_{\bm{k},GW}$ points and Fourier-interpolated to other $\bm{k}$-points. Two-particle quantities were expanded in a mixed product basis with $\left|\mathbf{q}+\mathbf{G}\right|$ cutoffs of 3~bohr$^{-1}$ for the interstitial functions and the Coulomb interaction. Above an energy $E_\mathrm{max}$, $\Sigma$ was replaced by a diagonal approximation, with $E_\mathrm{max}$ chosen for each metal, as listed in Table~\ref{tab:parameters}, so that no spurious (ghost) states appear due to numerical instabilities.

Spin--orbit coupling (SOC) was included for the heavier $4d$ and $5d$ metals Ag, Au, Pd, and Pt, where it splits the $d$ bands involved in the optical transitions. Because the $GW$ implementation requires spin-diagonal states, $\Sigma$ was converged without SOC in the SOC-compatible symmetry, and one further QS$GW$ iteration was then performed with the spin-diagonal part of SOC, treating the remaining terms perturbatively. Band structures were calculated with the full $\bm{L}\cdot\bm{S}$ coupling with this $\Sigma$, whereas $\varepsilon$ uses the same treatment of SOC as $\Sigma$. For Au, including SOC in every iteration does not converge but oscillates between nearby self-energies, whose $\varepsilon_2$, tested with reduced $\bm{k}$-point meshes, agrees with that obtained by this procedure to within 2\% of its maximum over the visible range.

\begin{table*}[tbp]
\caption{Crystal structures, lattice parameters $a$ (and $c$ for hcp Be), magnetism and SOC treatment, basis cutoffs $l_\mathrm{max}/l_\mathrm{max}^\mathrm{a}$, $\bm{k}$-point meshes for the self-consistent density ($n_{\bm{k}}$), the self-energy ($n_{\bm{k},GW}$) and the dielectric function ($n_{\bm{k},GW}^{\varepsilon}$), and the self-energy cutoff $E_\mathrm{max}$. Cubic meshes are given as $n$ for $n\times n\times n$.}
\label{tab:parameters}
\begin{ruledtabular}
\begin{tabular}{ccccccccc}
Metal & Structure & $a$ (\AA) & SOC/FM & $l_\mathrm{max}/l_\mathrm{max}^\mathrm{a}$ & $n_{\bm{k}}$ & $n_{\bm{k},GW}$ & $n_{\bm{k},GW}^{\varepsilon}$ & $E_\mathrm{max}$ (Ry) \\ \colrule
Li & bcc & 3.509 & -- & 4/5 & 10 & 10 & 40 & 5 \\
Na & bcc & 4.291 & -- & 3/4 & 10 & 10 & 48 & 2 \\
K & bcc & 5.328 & -- & 4/5 & 10 & 10 & 48 & 5 \\
Cs & bcc & 6.141 & -- & 4/5 & 10 & 10 & 48 & 5 \\
Be & hcp & 2.287, 3.583 & -- & 3/5 & $15{\times}15{\times}8$ & $15{\times}15{\times}8$ & $59{\times}59{\times}32$ & 5 \\
Al & fcc & 4.050 & -- & 4/5 & 10 & 12 & 60 & 5 \\[10pt]
Cu & fcc & 3.615 & -- & 4/5 & 12 & 10 & 48 & 6 \\
Ag & fcc & 4.086 & SOC & 4/5 & 8 & 10 & 48 & 5 \\
Au & fcc & 4.078 & SOC & 4/5 & 12 & 12 & 40 & 5 \\[10pt]
V & bcc & 3.024 & -- & 4/5 & 12 & 8 & 48 & 5 \\
Cr & bcc & 2.884 & -- & 4/5 & 14 & 8 & 48 & 5 \\
Fe & bcc & 2.867 & FM & 4/5 & 12 & 12 & 48 & 5 \\
Ni & fcc & 3.524 & FM & 4/5 & 16 & 14 & 48 & 5 \\
Pd & fcc & 3.890 & SOC & 4/5 & 12 & 12 & 48 & 5 \\
Pt & fcc & 3.923 & SOC & 3/4 & 16 & 12 & 48 & 4 \\
\end{tabular}
\end{ruledtabular}
\end{table*}

\subsection{Optical response}
\label{opticalresponse}
The PBE and QS$GW$ macroscopic dielectric functions were both calculated within the RPA including local-field effects,
\begin{equation}
\varepsilon_\mathrm{M}(\mathbf{q},\omega)=\frac{1}{\left[\varepsilon^{-1}(\mathbf{q},\omega)\right]_{00}},
\label{eq:epsM}
\end{equation}
where $\left[\varepsilon^{-1}\right]_{00}$ is the head ($\mathbf{G}=\mathbf{G}'=0$) of the inverse of the full dielectric matrix $\varepsilon_{\mathbf{G}\mathbf{G}'}(\mathbf{q},\omega)$ at a small but finite $\mathbf{q}=(0,0,0.005)\cdot2\pi/a$, approximating the optical limit $\mathbf{q}\to0$. For hcp Be, results for $\mathbf{q}$ along and perpendicular to its $c$ axis were averaged as $(2\varepsilon_\perp+\varepsilon_\parallel)/3$. The tetrahedron integration used a $\Gamma$-centered mesh of $n_{\bm{k},GW}^{\varepsilon}$ points, onto which $\Sigma$ was interpolated. The PBE calculations used the same $\mathbf{q}$, meshes, basis, and SOC treatment, so that the two differ only in the exchange-correlation potential.

At finite $\mathbf{q}$, the intraband transitions $\bm{k}\to\bm{k}+\mathbf{q}$ fill the region $\hbar\omega\lesssim\hbar v_\mathrm{F}q$, which the tetrahedron integration resolves correctly in the limit $\mathbf{q},\omega\to0$. This intraband response is not exactly the Drude part, because scattering rate (lifetime) effects are not included. It appears as an undamped peak in $\varepsilon_2$ below 0.1~eV (0.2~eV for Be). Above this peak, $\varepsilon_\mathrm{M}$ already contains the corresponding undamped free-carrier term $-\omega_\mathrm{p}^2/\omega^2$ in $\varepsilon_1$. The intraband response was therefore replaced by a damped Drude term,
\begin{equation}
\varepsilon^{\mathrm{Drude}}(\omega)=-\frac{\omega_\mathrm{p}^2}{\omega(\omega+i\Gamma)},
\label{eq:drude}
\end{equation}
where $\omega_\mathrm{p}^2/\omega^2+\varepsilon^{\mathrm{Drude}}(\omega)$ was added to $\varepsilon_\mathrm{M}$ above this energy and the peak below it was discarded; $\varepsilon_\mathrm{M}$ denotes this Drude-corrected dielectric function from here on. The plasma frequency $\omega_\mathrm{p}$ in Table~\ref{tab:drude} was calculated from the Fermi velocities of the same PBE or QS$GW$ band structure. It agrees to within 6\% (9\% for V and Fe and 7\% for Pt in QS$GW$) with the plasma frequency given by the weight of the discarded peak through the $f$-sum rule, $\int\omega\varepsilon_2\,d\omega=\pi\omega_\mathrm{p}^2/2$, so the replacement approximately conserves the intraband spectral weight. The relaxation rate $\Gamma=\varepsilon_0\omega_\mathrm{p}^2\rho$ was obtained from the measured room-temperature DC resistivity $\rho$~\cite{haynes2016crc}.

Because the QS$GW$ Hamiltonian is static and Hermitian, its quasiparticles have infinite lifetimes and unit spectral weight, and each interband transition contributes to $\varepsilon_\mathrm{M}$ with zero width. The interband part of $\varepsilon_\mathrm{M}$ of every metal was therefore broadened by the quasiparticle widths contained in the frequency-dependent self-energy $\Sigma(\omega)$ of the converged QS$GW$ Hamiltonian, evaluated on the $n_{\bm{k},GW}$ mesh. Near its pole, the Green's function of state $i$ is
\begin{equation}
G_i(\omega)\approx\frac{Z_i}{\hbar\omega-E_i+i\Gamma_i},
\label{eq:gqp}
\end{equation}
with the renormalization factor
\begin{equation}
Z_i=\left[1-\left.\frac{\partial\operatorname{Re}\Sigma_{ii}(\omega)}{\partial\hbar\omega}\right|_{\hbar\omega=E_i}\right]^{-1},
\label{eq:z}
\end{equation}
so that the quasiparticle peak of the spectral function is a Lorentzian of half-width $\Gamma_i=Z_i|\operatorname{Im}\Sigma_{ii}(E_i)|$ and weight $Z_i$. The renormalization factor $Z_i$ takes no part in the QS$GW$ self-consistency, which constructs $G$ with $Z=1$, and enters here only through $\Gamma_i$; the weights $Z_i<1$ were not applied, since without vertex corrections they would remove part of the interband spectral weight, as discussed in Sec.~\ref{interband}. A vertical transition from an occupied state $v$ to an unoccupied state $c$ combines two Lorentzians into one of half-width $\Gamma_v+\Gamma_c$. These widths were averaged over the transitions at each energy, weighted by the joint density of states,
\begin{equation}
\eta(E)=\frac{\sum_{\bm{k}}w_{\bm{k}}\sum_{vc}\left(\Gamma_{v\bm{k}}+\Gamma_{c\bm{k}}\right)g\left(E-E_{cv\bm{k}}\right)}{\sum_{\bm{k}}w_{\bm{k}}\sum_{vc}g\left(E-E_{cv\bm{k}}\right)},
\label{eq:eta}
\end{equation}
where the sums run over the irreducible $\bm{k}$-points of the $n_{\bm{k},GW}$ mesh, with symmetry weights $w_{\bm{k}}$, and over both spins for Fe and Ni, $E_{cv\bm{k}}=E_{c\bm{k}}-E_{v\bm{k}}$, and $g$ is a Gaussian with a standard deviation of 0.3~eV. On a finite mesh, each transition lies at a discrete energy $E_{cv\bm{k}}$, so that $g$ is needed to select the transitions contributing at $E$, as in the Gaussian smearing of a density of states, while its rapidly decaying tails keep $\eta(E)$ local in energy. Each interband transition was then assigned a causal Lorentzian shape of half-width $\eta(E)$,
\begin{multline}
\varepsilon(\omega)=\varepsilon_\mathrm{M}(\omega)+\frac{2}{\pi}\int_0^\infty E\,\varepsilon_2^\mathrm{inter}(E)\\
\times\left\{\frac{1}{E^2-\left[\hbar\omega+i\eta(E)\right]^2}-\frac{1}{E^2-\left[\hbar\omega+i0^+\right]^2}\right\}dE,
\label{eq:broad}
\end{multline}
where $\varepsilon_2^\mathrm{inter}$ is the imaginary part of $\varepsilon_\mathrm{M}$ above the intraband peak, without the Drude term. The second term removes the unbroadened interband contribution and leaves the intraband part of $\varepsilon_\mathrm{M}$ unchanged. The integral was evaluated analytically, with $\varepsilon_2^\mathrm{inter}$ and $\eta$ linearly interpolated between the energy grid points. The same $\eta$ was applied to the PBE spectra, so that the two methods differ only in their band structures.

The normal-incidence reflectivity was evaluated as $R(\omega)=\left|(\tilde{n}(\omega)-1)/(\tilde{n}(\omega)+1)\right|^2$, with the complex refractive index $\tilde{n}=n+i\kappa=\sqrt{\varepsilon}$ and the broadened $\varepsilon$ from Eq.~(\ref{eq:broad}). Visible colors were calculated from $R(\omega)$ between 380 and 780~nm  using the International Commission on Illumination (CIE) 1931 $2^\circ$ standard observer and the CIE D65 standard illuminant~\cite{smith1931cie,cie2019d65}, and expressed as CIE $L^*a^*b^*$ coordinates, where $L^*$ is the lightness and $a^*$ and $b^*$ the red--green and yellow--blue components, and as sRGB values for digital display. Calculated colors were compared with experiment through the color difference $\Delta E^*_{ab}=\sqrt{(\Delta L^*)^2+(\Delta a^*)^2+(\Delta b^*)^2}$. Calculated dielectric function and reflectivity spectra were compared with experimentally measured or derived spectra of Rasigni and Rasigni for Li~\cite{rasigni1977optical}, Smith for Na, K~\cite{smith1969optical}, and Cs~\cite{smith1970optical}, Raki\'{c} for Al~\cite{rakic1995algorithm}, Raki\'{c} \textit{et al.}\ for Be, Cr, Pd, and Pt~\cite{rakic1998optical}, and Johnson and Christy for Cu, Ag, and Au~\cite{johnson1972optical} and for V, Fe, and Ni~\cite{johnson1974optical}.

\subsection{Convergence and computational cost}
\label{convergence}
All parameters were converged separately for each metal, each being varied in turn until $\varepsilon_2$ stabilized over 1.5--6~eV; $n_{\bm{k},GW}$ was instead converged to about 0.02~eV in the quasiparticle energies within 3~eV of the Fermi level, and $E_\mathrm{max}$ was limited by the appearance of ghost states. The plasma frequency was converged separately, on $\bm{k}$ meshes of up to $120^3$ points, to about 0.01~eV (0.03~eV for Be). Toward low energies, below about 1.5~eV for Be, Fe, and Pt and 1~eV for V, Cr, Ni, and Pd, the dielectric functions could not be converged with respect to $n_{\bm{k},GW}^{\varepsilon}$ at affordable cost, and this range is excluded from the quantitative comparison. In these metals, the low-energy interband transitions take place between closely spaced bands near the Fermi level, within a small part of the Brillouin zone, and converge only slowly with the mesh, whereas $\varepsilon_2$ at higher energies changes by only 1--2\% between the two densest meshes.

The additional cost of QS$GW$ lies in the self-consistent self-energy, which takes about two to three orders of magnitude longer than the PBE self-consistent cycle; an iteration with SOC takes about twice as long as one without. The RPA dielectric function with local-field effects on the dense $n_{\bm{k},GW}^{\varepsilon}$ mesh is, however, itself expensive: it accounts for almost all of the cost of the PBE spectra and takes a similar time with either Hamiltonian. For the metals studied in this work, a complete QS$GW$ spectrum therefore costs less than twice as much computer time as the PBE one for Li, Na, Al, Cu, V, and Cr, and up to around an order of magnitude more for Ni and the metals with SOC, where the self-energy cycle dominates.

\begin{table}[tbp]
\caption{Calculated and experimental plasma frequencies $\hbar\omega_\mathrm{p}$ and Drude relaxation rates $\hbar\Gamma=\hbar\varepsilon_0\omega_\mathrm{p}^2\rho$ for PBE and QS$GW$. The experimental $\hbar\omega_\mathrm{p}$ are Drude fits to infrared optical constants~\cite{ordal1985optical}, the Drude term $\sqrt{f_0}\,\hbar\omega_\mathrm{p}$ of Lorentz--Drude fits for Be and Cr~\cite{rakic1998optical}, and $\hbar(ne^2/\varepsilon_0m_\mathrm{opt})^{1/2}$ from the infrared optical masses for Li~\cite{hodgson1966optical,smith1970optical}, Na, K~\cite{smith1969optical}, and Cs~\cite{smith1970optical}.}
\label{tab:drude}
\begin{ruledtabular}
\begin{tabular}{cccccc}
\multirowhead{Metal} & \multicolumn{3}{c}{$\hbar\omega_\mathrm{p}$ (eV)} & \multicolumn{2}{c}{$\hbar\Gamma$ (meV)} \\ \cmidrule(lr){2-4} \cmidrule(lr){5-6}
~ & PBE & QS$GW$ & Expt. & PBE & QS$GW$ \\ \colrule
Li & 6.58 & 6.37 & 6.38~\cite{hodgson1966optical,smith1970optical} & 54.0 & 50.6 \\
Na & 5.82 & 5.57 & 5.56~\cite{smith1969optical} & 21.7 & 19.9 \\
K & 4.13 & 4.04 & 3.96~\cite{smith1969optical} & 16.6 & 15.8 \\
Cs & 3.11 & 3.08 & 3.16~\cite{smith1970optical} & 26.7 & 26.2 \\
Be & 5.69 & 5.86 & 5.36~\cite{rakic1998optical} & 15.5 & 16.4 \\
Al & 12.44 & 12.30 & 14.75~\cite{ordal1985optical} & 55.1 & 53.9 \\[10pt]
Cu & 8.96 & 9.28 & 7.39~\cite{ordal1985optical} & 18.1 & 19.4 \\
Ag & 9.13 & 9.53 & 9.01~\cite{ordal1985optical} & 17.8 & 19.4 \\
Au & 8.75 & 9.39 & 9.03~\cite{ordal1985optical} & 22.8 & 26.2 \\[10pt]
V & 7.87 & 6.96 & 5.16~\cite{ordal1985optical} & 163.9 & 128.4 \\
Cr & 6.75 & 5.91 & 4.41~\cite{rakic1998optical} & 76.6 & 58.7 \\
Fe & 6.45 & 5.84 & 4.09~\cite{ordal1985optical} & 53.7 & 44.0 \\
Ni & 6.98 & 6.52 & 4.88~\cite{ordal1985optical} & 45.4 & 39.7 \\
Pd & 7.07 & 6.71 & 5.46~\cite{ordal1985optical} & 70.8 & 63.8 \\
Pt & 7.51 & 7.36 & 5.15~\cite{ordal1985optical} & 79.7 & 76.4 \\
\end{tabular}
\end{ruledtabular}
\end{table}

\section{Results}
\label{results}
\subsection{Overview of the benchmark}
\label{overview}
\begin{figure*}[tbp]
\includegraphics[width=\textwidth]{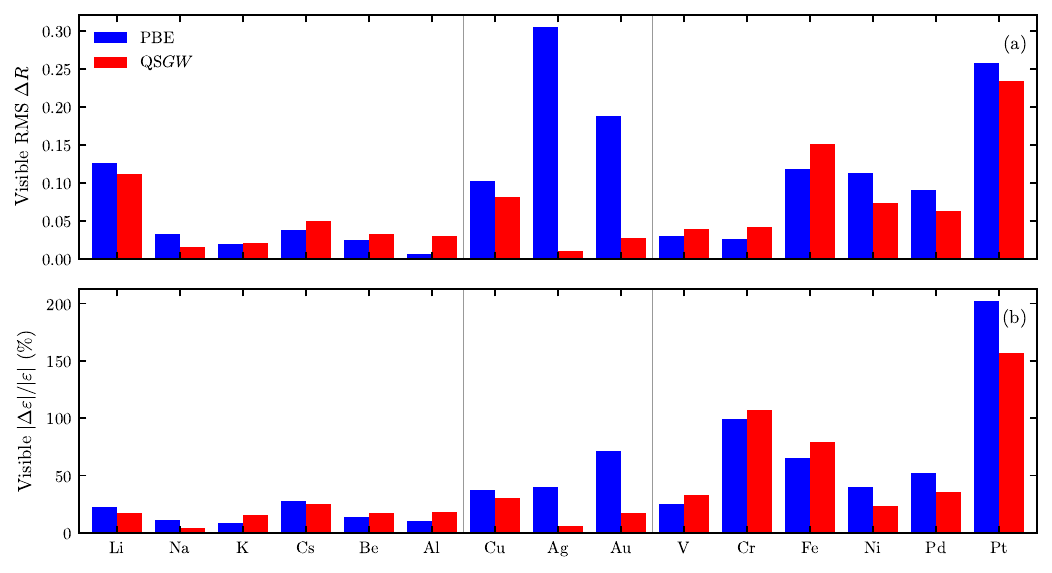}
\caption{(a) Root-mean-square deviation $\Delta R$ of the calculated normal-incidence reflectivity and (b) mean relative deviation $\lvert\Delta\varepsilon\rvert/\lvert\varepsilon\rvert$ of the complex dielectric function from experiment over the visible range, for PBE and QS$GW$, grouped into simple, noble, and transition metals.}
\label{fig:summary}
\end{figure*}

Figure~\ref{fig:summary}(a) summarizes the agreement of the calculated visible reflectivities with experiment as the root-mean-square deviation $\Delta R$ between 1.59 and 3.26~eV (380--780~nm). Because $R$ only weakly depends on $\varepsilon$ where $\lvert\varepsilon\rvert$ is large, Fig.~\ref{fig:summary}(b) also shows the mean relative deviation $\lvert\Delta\varepsilon\rvert/\lvert\varepsilon\rvert$ of the complex dielectric function over the same range. Three regimes can be distinguished. For the noble metals Ag and Au, QS$GW$ reduces $\Delta R$ substantially, from 0.306 to 0.010 for Ag and from 0.188 to 0.027 for Au. For the metals whose reflectivity PBE already reproduces well (K, Be, Al, V, and Cr, all with $\Delta R\lesssim0.03$ in PBE), QS$GW$ changes $\Delta R$ by at most 0.03 in either direction. This agreement, however, does not extend to $\varepsilon$ in all of them: $\lvert\Delta\varepsilon\rvert/\lvert\varepsilon\rvert$ is around 30\% for V and 100\% for Cr. For the remaining metals, the change is moderate and of either sign: QS$GW$ reduces $\Delta R$ for Li, Na, Cu, Ni, and Pd, and increases it for Fe and, slightly, for Cs, although it improves $\varepsilon$ of Cs. For Pt, both methods overestimate the visible reflectivity by 0.23--0.26, owing to a numerical artifact discussed in Sec.~\ref{transition}.

\subsection{Simple metals}
\label{simple}
\begin{figure*}[tbp]
\includegraphics[width=\textwidth]{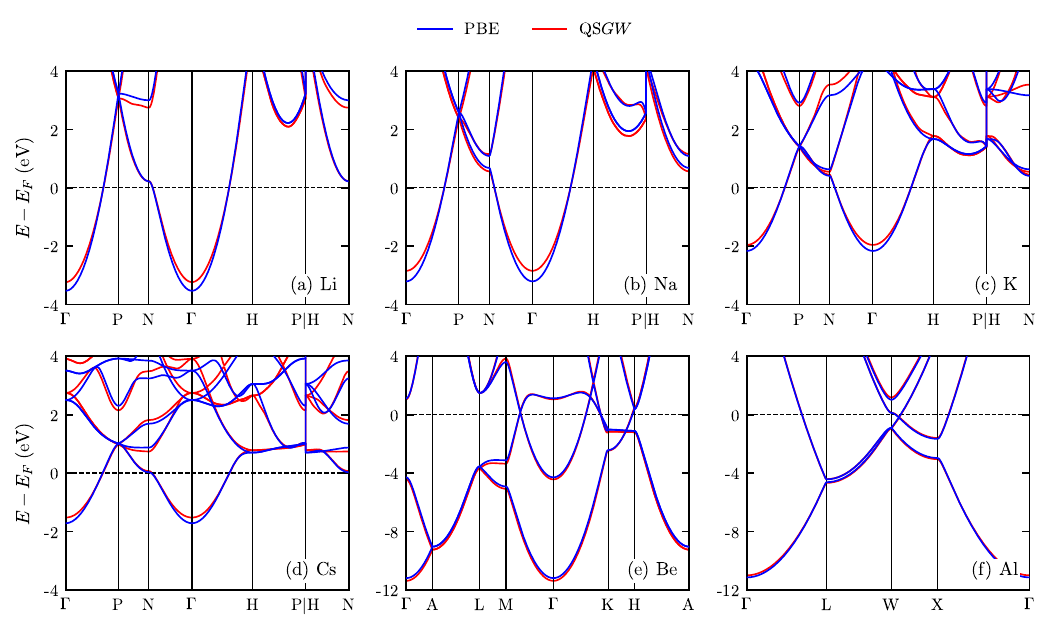}
\caption{Band structures of the simple metals calculated with PBE and QS$GW$.}
\label{fig:simple_bands}
\end{figure*}

\begin{figure*}[tbp]
\includegraphics[width=\textwidth]{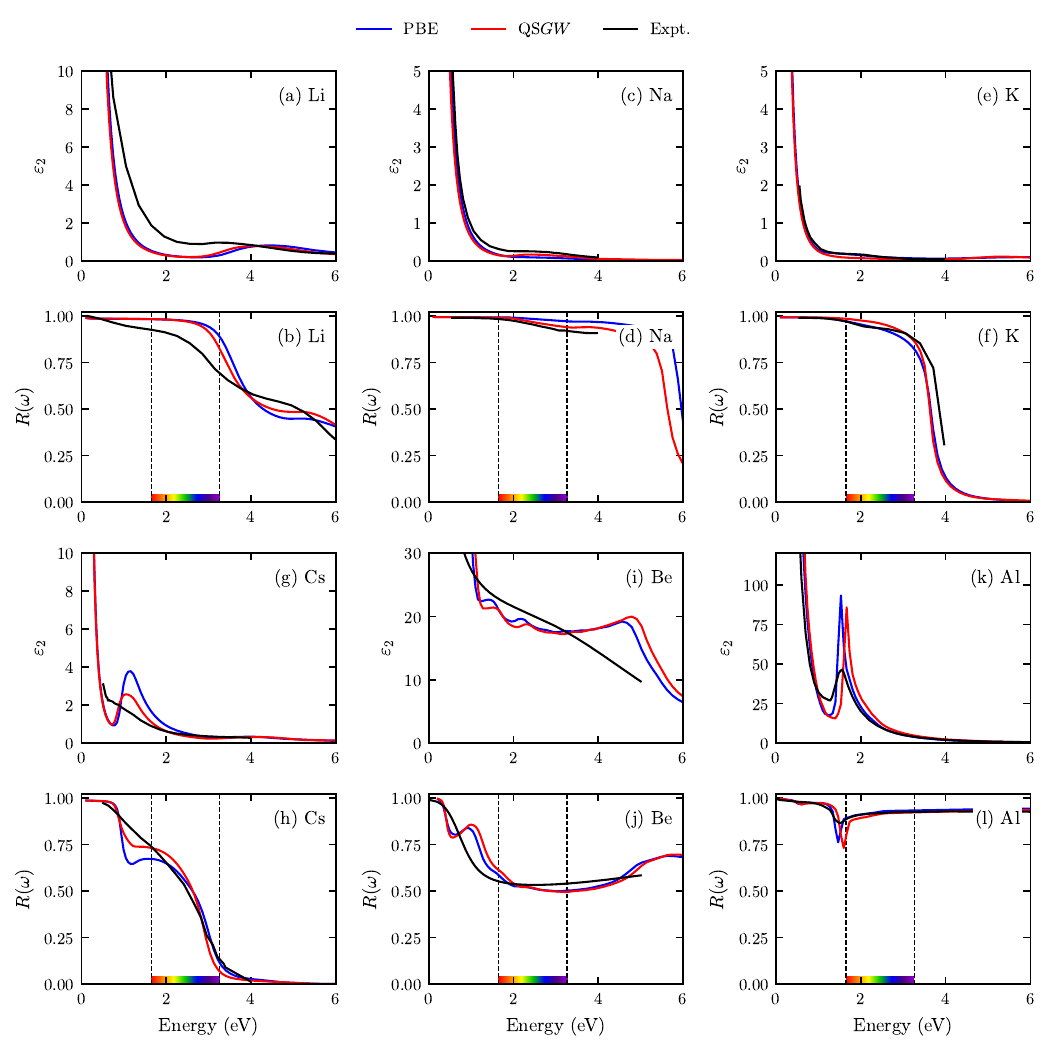}
\caption{Imaginary part of the dielectric function $\varepsilon_2$ and normal-incidence reflectivity $R$ of the simple metals, calculated with PBE and QS$GW$ and compared with experiment. The interband transitions have been broadened by the QS$GW$ quasiparticle widths $\eta(E)$ in both methods, and the undamped intraband peak below 0.1~eV (0.2~eV for Be) has been replaced by the damped Drude term of Eq.~(\ref{eq:drude}). The visible range is marked.}
\label{fig:simple}
\end{figure*}

Figure~\ref{fig:simple_bands} shows that QS$GW$ narrows the occupied band of the alkali metals by around 10\%: from 3.52 to 3.23~eV for Li, 3.20 to 2.84~eV for Na, 2.16 to 1.95~eV for K, and 1.72 to 1.52~eV for Cs. This is consistent with a previous study showing that QS$GW$ brings the calculated bandwidths of Li, Na, and K into closer agreement with experiment~\cite{friedrich2022quasiparticle}. In contrast, the occupied bandwidths of Be and Al change by less than 2\%. Figure~\ref{fig:simple} shows that the visible response of the alkali metals is dominated by the free-carrier term, and the reflectivity is close to unity up to the screened plasma frequency $\tilde{\omega}_\mathrm{p}$, at which $\varepsilon_1$ crosses zero and $R$ drops. The narrower bands lower the Fermi velocities and hence the plasma frequencies, as shown in Table~\ref{tab:drude}: for Li, Na, and K, the QS$GW$ $\omega_\mathrm{p}$ lies within 2\% of the values obtained from the measured infrared optical masses~\cite{hodgson1966optical,smith1969optical,smith1970optical}, whereas PBE overestimates them by 3--5\%; for Cs, both methods lie about 2\% below the measured value~\cite{smith1970optical}. The lower $\omega_\mathrm{p}$ moves $\hbar\tilde{\omega}_\mathrm{p}$ of Li and Na down by about 0.3~eV, to within about 0.15~eV of the measured values in Table~\ref{tab:plasma}, from 0.2--0.4~eV above them in PBE. Both methods underestimate K by about 0.2~eV; for Cs, PBE agrees with experiment to within 0.01~eV, whereas QS$GW$ lies 0.14~eV below it.

\begin{table}[tbp]
\caption{Screened plasma frequencies $\hbar\tilde{\omega}_\mathrm{p}$, calculated with PBE and QS$GW$ and obtained from the experimental optical constants. For Na, the zero crossing lies outside the measured range and was determined by Smith from the measured $\varepsilon_1$~\cite{smith1969optical}. Be is omitted, as no measured value is available. For Li and Cs, $\varepsilon_2$ at the crossing is 0.2--0.4, so that $\hbar\tilde{\omega}_\mathrm{p}$ differs from the maximum of the loss function $-\operatorname{Im}(1/\varepsilon)$ by about 0.1~eV, within the 0.3~eV spacing of the measured Li data. For Li, the crossing is determined by interpolation of the tabulated optical constants from Ref.~\cite{rasigni1977optical}, although the reference itself reports a value of 6.73~eV.}
\label{tab:plasma}
\begin{ruledtabular}
\begin{tabular}{cccc}
\multirowhead{Metal} & \multicolumn{3}{c}{$\hbar\tilde{\omega}_\mathrm{p}$ (eV)} \\ \cmidrule(lr){2-4}
~ & PBE & QS$GW$ & Expt. \\ \colrule
Li & 7.07 & 6.79 & 6.64~\cite{rasigni1977optical} \\
Na & 5.87 & 5.57 & 5.65~\cite{smith1969optical} \\
K & 3.66 & 3.60 & 3.84~\cite{smith1969optical} \\
Cs & 3.03 & 2.90 & 3.04~\cite{smith1970optical} \\
Al & 15.70 & 15.93 & 14.93~\cite{rakic1995algorithm} \\
\end{tabular}
\end{ruledtabular}
\end{table}

Below $\tilde{\omega}_\mathrm{p}$, both methods reproduce the visible reflectivities of Na, K, and Cs to within $\Delta R\approx0.05$. Li is an exception: integrated between 1.5 and 5~eV, the measured $\varepsilon_2$ is approximately twice the value predicted by either computational method, and both methods overestimate $R$ across the visible range, by 0.06--0.20 (RMS 0.11--0.13). Since the 8\% narrowing of the occupied band in QS$GW$ leaves $\varepsilon_2$ of Li almost unchanged, this discrepancy is unlikely to originate from the quasiparticle band structure, and points instead to absorption processes beyond the present treatment, such as phonon-assisted transitions, or to the condition of the measured samples. The reference films were deposited and measured at 6~K, but films prepared and measured at room temperature, well above the low-temperature phase transition of bulk Li, gave similar reflectance~\cite{rasigni1977optical} and, above 2~eV, similar $\varepsilon_2$~\cite{inagaki1976optical}, which argues against a bulk low-temperature close-packed structure, as proposed by Ashcroft~\cite{ashcroft1989quantum}, as the origin, although such a structure might persist at the film interfaces~\cite{ashcroft1989quantum}. Rasigni and Rasigni attributed the excess absorption to the surface roughness of the deposits~\cite{rasigni1977optical}, and showed that granular Li films absorb strongly in the visible through plasma resonances of the grains~\cite{rasigni1977optical2}.

In Be and Al, interband transitions between nearly parallel bands produce absorption peaks in the infrared. For Al, the peak lies at 1.53~eV in PBE and 1.67~eV in QS$GW$, compared with 1.56~eV in experiment, and is about twice as high as measured in both methods, as seen in previous work~\cite{pogodaeva2021dielectric}. The upward shift in QS$GW$ produces the small increase in $\Delta R$ from 0.01 to 0.03, and $\hbar\tilde{\omega}_\mathrm{p}$ of Al is overestimated by 0.8--1.0~eV in both methods. For Be, the corresponding peak lies below 1~eV, where $\varepsilon_\mathrm{M}$ is not strictly converged with respect to $n_{\bm{k},GW}^{\varepsilon}$, and the visible reflectivity agrees with experiment to within $\Delta R\approx0.03$ in both methods.

\subsection{Noble metals}
\label{noble}
\begin{figure*}[tbp]
\includegraphics[width=\textwidth]{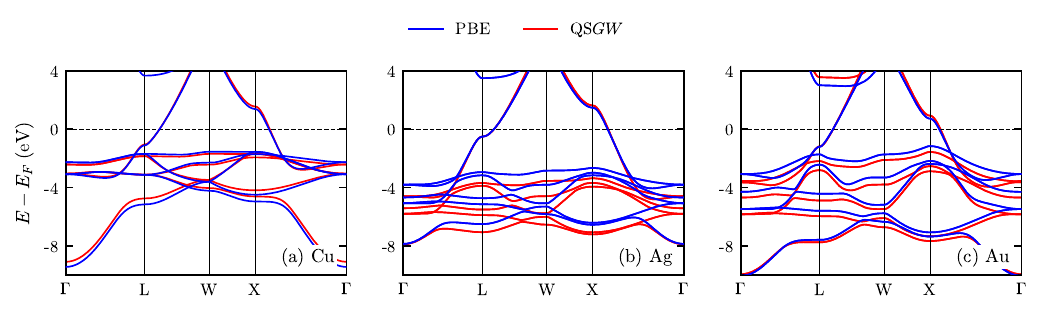}
\caption{As Fig.~\ref{fig:simple_bands}, for the noble metals. Ag and Au include the full $\bm{L}\cdot\bm{S}$ coupling.}
\label{fig:noble_bands}
\end{figure*}

\begin{table*}[tbp]
\caption{Reflectivity edges of the noble metals and CIE $L^*a^*b^*$ color coordinates calculated with PBE and QS$GW$ and from the experimental optical constants~\cite{johnson1972optical}, together with the color differences $\Delta E^*_{ab}$ from experiment.}
\label{tab:noble}
\begin{ruledtabular}
\begin{tabular}{cccccccc}
\multirowhead{Metal} & \multicolumn{3}{c}{Edge (eV)} & \multicolumn{3}{c}{$L^*,a^*,b^*$} & $\Delta E^*_{ab}$ \\ \cmidrule(lr){2-4} \cmidrule(lr){5-7}
~ & PBE & QS$GW$ & Expt. & PBE & QS$GW$ & Expt. & PBE/QS$GW$ \\ \colrule
Cu & 1.63 & 1.77 & 2.07 & 85.5, 0.0, 9.5 & 86.0, $-0.2$, 9.3 & 86.1, 12.0, 13.1 & 12.6/12.8 \\
Ag & 2.89 & 3.56 & 3.80 & 99.7, $-2.9$, 5.6 & 99.7, $-0.1$, 0.3 & 99.4, 0.1, 0.4 & 6.0/0.4 \\
Au & 1.99 & 2.38 & 2.44 & 74.5, 9.8, 3.3 & 91.0, 6.4, 35.3 & 90.3, 4.9, 34.0 & 34.8/2.1 \\
\end{tabular}
\end{ruledtabular}
\end{table*}

\begin{figure*}[tbp]
\includegraphics[width=\textwidth]{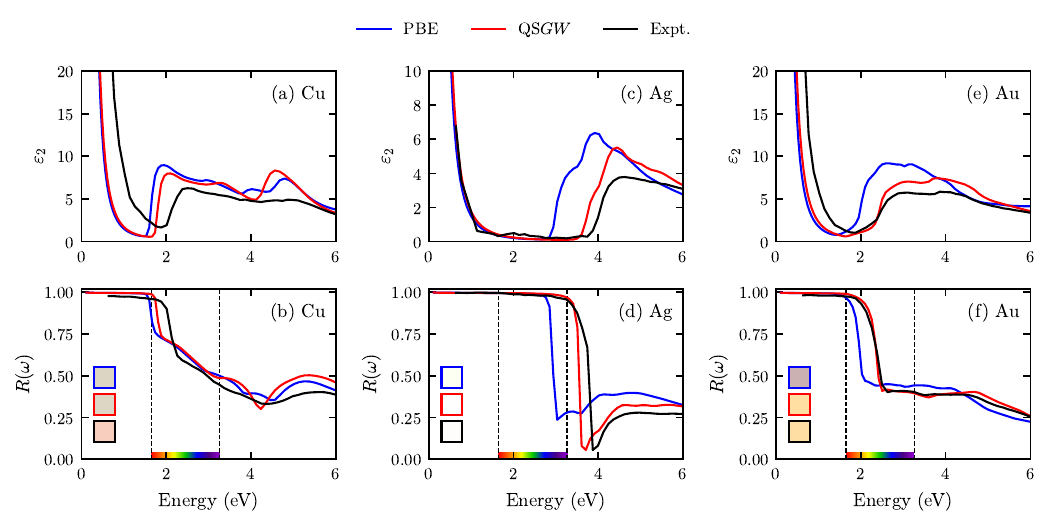}
\caption{As Fig.~\ref{fig:simple}, for the noble metals. The squares show the colors calculated with PBE (blue outline) and QS$GW$ (red outline) and obtained from the measured optical constants (black outline).}
\label{fig:noble}
\end{figure*}

Figure~\ref{fig:noble_bands} shows the band structures of the noble metals. Their visible optical response is governed by the onset of transitions from the occupied $d$ bands to the $sp$ states at the Fermi level. Below this onset, reflectivity is close to unity; above it, the reflectivity drops, and the position of this edge, defined as the energy of the steepest decrease of $R$ and located to within about 0.05~eV (half the energy-grid spacing), determines the color. Figure~\ref{fig:noble} and Table~\ref{tab:noble} show that PBE places the edge too low for all three metals, by 0.44~eV for Cu, 0.91~eV for Ag, and 0.45~eV for Au, consistent with the well-known underbinding of the occupied $d$ states in semilocal DFT~\cite{rangel2012band,prandini2019photorealistic}. As a result, PBE predicts Au to be too dark and only weakly colored, as the color profiles in Fig.~\ref{fig:noble} show, with a color difference from experiment of $\Delta E^*_{ab}=35$.

QS$GW$ moves the occupied $d$ bands down: at $\Gamma$, their mean energy is lowered by 0.76~eV for Ag and 0.43~eV for Au, as found previously for Au with QS$GW$ but not with $G_0W_0$~\cite{rangel2012band}. This shifts the edge of Ag to within 0.25~eV of experiment and that of Au to within the grid resolution, and reduces their color differences to $\Delta E^*_{ab}=0.4$ and 2.1. In Ag, the edge coincides with $\hbar\tilde{\omega}_\mathrm{p}$ at 3.8~eV, and the QS$GW$ edge at 3.56~eV removes the spurious reflectivity minimum that PBE places inside the visible range, consistent with the recovery of the Ag plasmon peak when its $d$ bands were lowered empirically in the local-density approximation~\cite{zhukov2001corrected}.

In Cu, however, QS$GW$ lowers the mean energy of the occupied $3d$ levels at $\Gamma$ by only 0.04~eV and shifts the edge by only 0.14~eV, leaving it 0.30~eV below experiment, and the calculated color remains far too neutral in both methods ($a^*\approx0$ compared with the measured 12.0, $\Delta E^*_{ab}\approx13$). The visible $\Delta R$ is nevertheless reduced from 0.10 to 0.08. $G_0W_0$, in contrast, has been reported to lower the $3d$ bands of Cu toward photoemission~\cite{marini2001quasiparticle}, a difference that remains to be understood.

Above the edge, the interband $\varepsilon_2$ is too large in both methods: integrated between 1.5 and 5~eV, the QS$GW$ $\varepsilon_2$ exceeds experiment by 35\%, 41\%, and 20\% for Cu, Ag, and Au, respectively. The plasma frequencies of Ag and Au in Table~\ref{tab:drude} agree with the infrared Drude fits to within 6\% in both methods, whereas those of Cu exceed the fitted value by more than 20\%.

\subsection{Transition metals}
\label{transition}
\begin{figure*}[tbp]
\includegraphics[width=\textwidth]{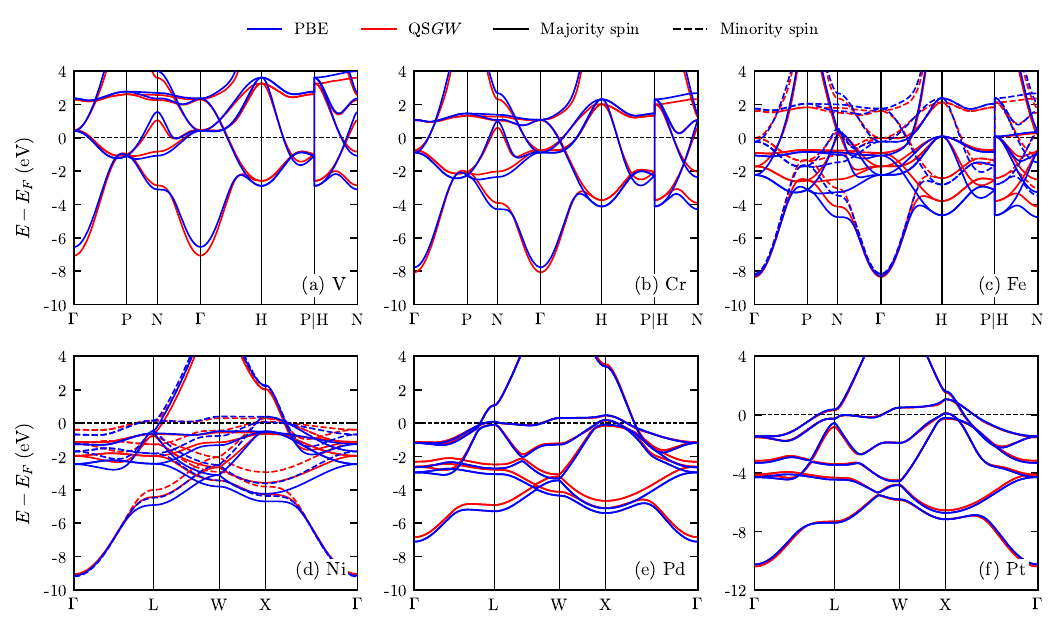}
\caption{As Fig.~\ref{fig:simple_bands}, for the transition metals. For the ferromagnets Fe and Ni, majority-spin bands are shown as solid and minority-spin bands as dashed lines. Pd and Pt include the full $\bm{L}\cdot\bm{S}$ coupling.}
\label{fig:transition_bands}
\end{figure*}

\begin{figure*}[tbp]
\includegraphics[width=\textwidth]{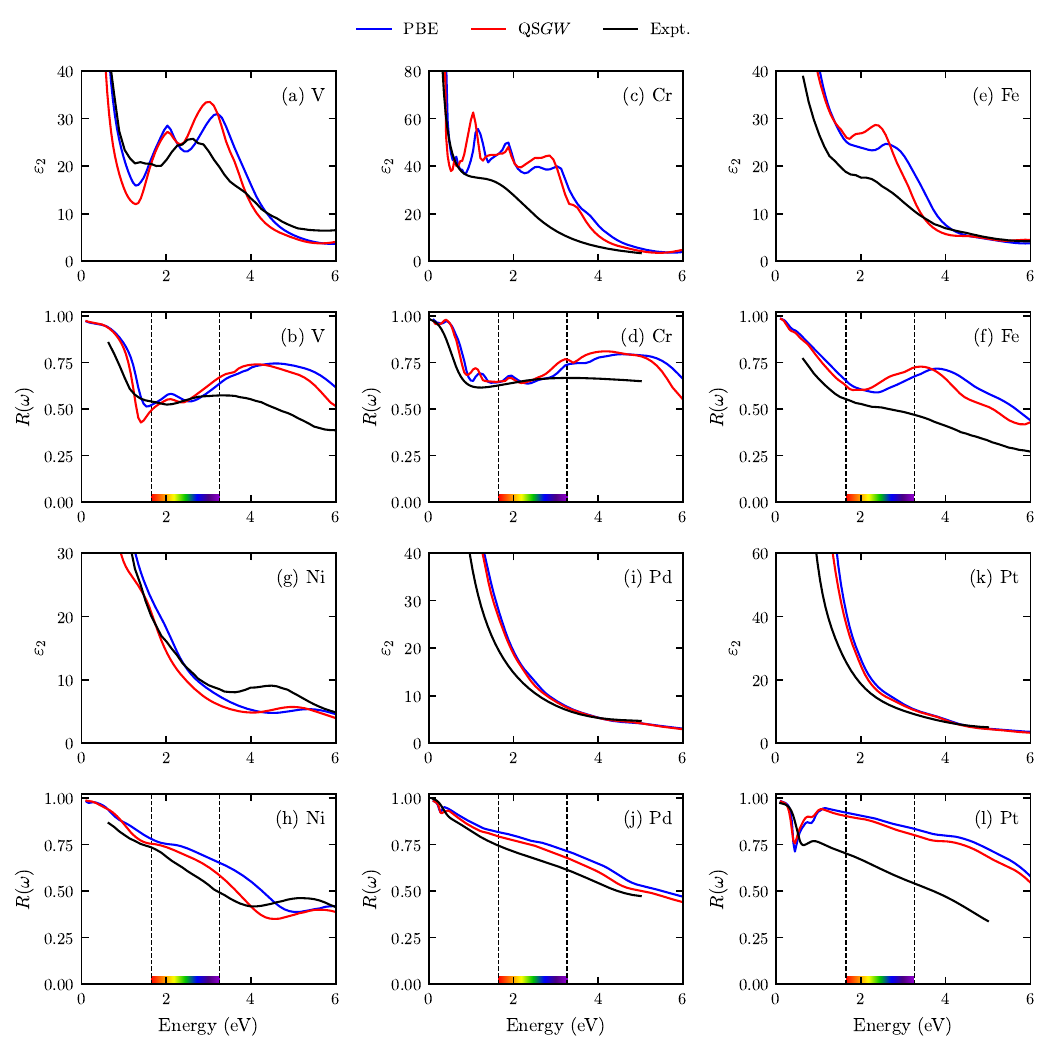}
\caption{As Fig.~\ref{fig:simple}, for the transition metals.}
\label{fig:transition}
\end{figure*}

In V, Cr, Fe, Ni (minority spin), Pd, and Pt, the $d$ bands cross the Fermi level, as shown in Fig.~\ref{fig:transition_bands}, and $d\to d$ transitions contribute to the optical response from close to zero energy. Without quasiparticle lifetimes, these transitions appear as sharp structures in $\varepsilon_2$ that are not observed in experiment, and the QS$GW$ quasiparticle widths smooth them only partly, as discussed in Sec.~\ref{lifetimes}.

For V and Cr, QS$GW$ changes the visible reflectivity little (Fig.~\ref{fig:transition}). Integrated between 1.5 and 5~eV, the calculated $\varepsilon_2$ of V exceeds experiment by about 15\% in both methods, whereas that of Cr is about twice the measured value; the neglect of the spin-density wave of Cr may contribute to this discrepancy. For Pd, QS$GW$ reduces $\Delta R$ from 0.09 to 0.06, and $\varepsilon_2$ exceeds experiment by 16--20\%.

The ferromagnets Fe and Ni respond differently to quasiparticle self-consistency. QS$GW$ increases the spin moments from 2.25 to 2.30$\mu_\mathrm{B}$ for Fe and from 0.62 to 0.73$\mu_\mathrm{B}$ for Ni, compared with measured saturation moments of 2.22 and 0.62$\mu_\mathrm{B}$~\cite{danan1968new}, of which about 0.08 and 0.05$\mu_\mathrm{B}$ are orbital~\cite{meyer1961experimental}. For Ni, earlier QS$GW$ calculations give a similar moment, which Sponza \textit{et al.}\ attributed to the spin fluctuations missing from QS$GW$~\cite{sponza2017self}. They showed that reducing the moment to the measured value with a static magnetic field, applied throughout the self-consistency, also brings the exchange splitting into agreement with photoemission, but since this requires the measured moment as input, it is not applied here. For Fe, the same authors obtained 2.20$\mu_\mathrm{B}$. QS$GW$ increases $\Delta R$ from 0.12 to 0.15 for Fe, but reduces it from 0.11 to 0.07 for Ni despite the overestimated moment. For Fe, Ni, Pd, and Pt, the calculated reflectivity lies above experiment over the whole visible range in both methods, by 0.1 on average for Fe, Ni, and Pd.

For Pt, the calculated $\varepsilon_2$ contains a spurious peak below about 1.5~eV that decreases only slowly with the $\bm{k}$-point mesh: increasing $n_{\bm{k},GW}^{\varepsilon}$ from 48 to 70 reduces the visible $\Delta R$ of the unbroadened spectra only from 0.26 to 0.22 in PBE and from 0.24 to 0.22 in QS$GW$, whereas an independent PBE calculation in the optical limit $\mathbf{q}=0$ with the same treatment of SOC gives $\Delta R=0.09$. The overestimated reflectivity of Pt in Fig.~\ref{fig:summary} is therefore dominated by this numerical artifact, and the comparison between PBE and QS$GW$ for Pt is only qualitative.

\section{Discussion}
\label{discussion}
\subsection{Quasiparticle lifetimes}
\label{lifetimes}
\begin{figure*}[tbp]
\includegraphics[width=\textwidth]{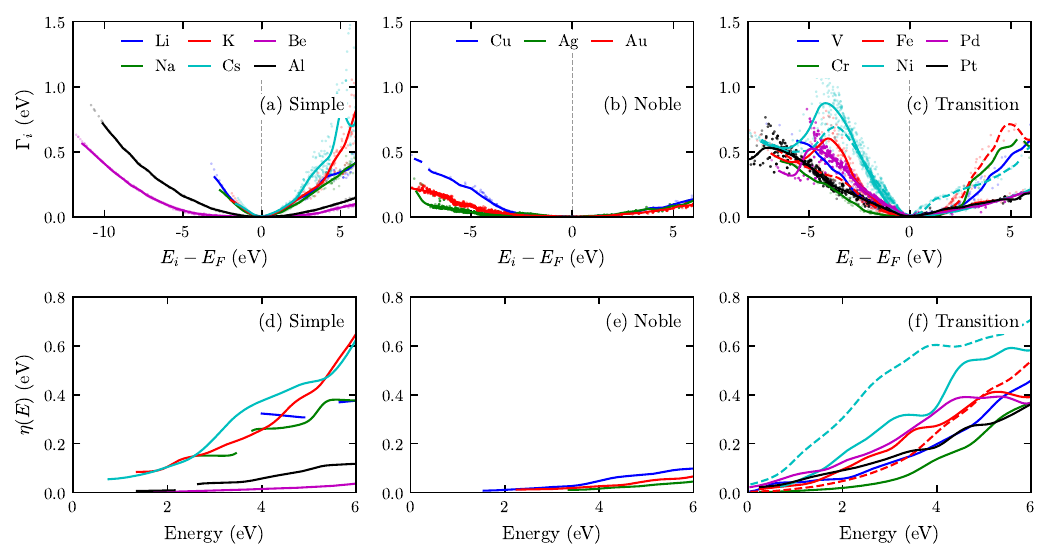}
\caption{(a)--(c) Quasiparticle half-widths $\Gamma_i=Z_i|\operatorname{Im}\Sigma_{ii}(E_i)|$ of the states on the $n_{\bm{k},GW}$ mesh (dots) and their averages with the Gaussian $g$ (lines), and (d)--(f) transition widths $\eta(E)$ of Eq.~(\ref{eq:eta}), calculated with QS$GW$ for the simple, noble, and transition metals. For Fe and Ni, the majority-spin values are solid and the minority-spin values dashed; the $\eta$ applied to their spectra averages over both spins. The averages and $\eta$ are shown where the density of states and the joint density of states, respectively, exceed 0.05 per eV, below which too few states or transitions on the $n_{\bm{k},GW}$ mesh fall within $g$ for a representative average at $E$, leaving gaps for Li, Na, and Al in (d). Within these gaps, $\eta$ is set by the transitions nearest in energy, but little interband absorption lies there to broaden.}
\label{fig:lifetimes}
\end{figure*}

Figure~\ref{fig:lifetimes} shows the quasiparticle widths of all 15 metals. $\operatorname{Im}\Sigma$ vanishes at the Fermi level, approximately quadratically in most metals, as expected for a Fermi liquid, and $\Gamma_i$ remains below 0.04~eV within 0.3~eV of the Fermi level in every metal. The occupied $d$ states of the noble metals remain sharp, with average half-widths below 0.04~eV down to 3~eV below the Fermi level in Cu and 4~eV in Ag and Au. In Ni, the majority-spin $d$ states broaden from 0.03~eV within 1~eV of the Fermi level to about 0.2~eV between 1 and 2~eV and 0.5--0.9~eV further below. For the metals with $d$ bands at the Fermi level, the zero-width $d\to d$ transitions are a source of error that these widths could in principle remove, but $\eta(E)$ remains too small to significantly reduce $\Delta R$ across the visible range. Broadening changes the visible $\Delta R$ by at most 0.01, except for Li and Cs (0.02) and for Ni, where it falls from 0.10 to 0.07 in QS$GW$. The QS$GW$ widths remove most of the $d\to d$ structure of Ni, whose broadened $\varepsilon_2$ is as smooth as the measured one~\cite{johnson1974optical}, but not V and Fe, whose broadened interband peaks remain well above experiment. The missing damping may instead arise from scattering processes beyond the $GW$ approximation as applied here, such as electron--phonon scattering, recently included through phonon-assisted absorption below the interband onset of Cu, Ag, and Au~\cite{zhang2026optical}, or from the measurements themselves, through the finite resolution and the defects, grain boundaries, and surface roughness of the evaporated films.

The calculated plasma frequencies of all six metals with $d$ bands at the Fermi level exceed the experimental Drude fits in Table~\ref{tab:drude}, by 23--58\% in both methods, far more than those of most simple and noble metals; for Fe, Ni, and Pd this is consistent with their overestimated visible reflectivity. The experimental values are less reliable for these metals, as interband absorption sets in close to zero energy and cannot be cleanly separated from the free-carrier response in a Drude fit. Nevertheless, the systematic overestimate in both methods suggests that many-body interactions reduce the free-carrier weight in the real metals, likely due to the coupling of the carriers to spin fluctuations and phonons, which enhances their effective masses but is included in neither PBE nor QS$GW$.

\subsection{Interband spectral weight}
\label{interband}
Independently of the band positions, the calculated interband absorption of noble and transition metals is generally too strong: integrated between 1.5 and 5~eV, the QS$GW$ $\varepsilon_2$ exceeds experiment by 14--41\% for Al, Cu, Ag, Au, V, Fe, and Pd, and by about 90\% for Cr, with similar or larger excesses in PBE except for Al; among the noble and transition metals, only Ni is too weak, by 22\%. Although $Z$ enters the widths $\Gamma_i$, every quasiparticle still carries its full spectral weight, $Z=1$, and the interaction between the excited electron and hole is neglected. Including the spectral weight $Z<1$ of the dressed quasiparticles without the corresponding vertex corrections would remove a fraction $1-Z^2$ of the interband weight and violate the $f$-sum rule; in a consistent treatment, the vertex corrections in both the polarizability and the self-energy cancel the factors of $Z$~\cite{kotani2007quasiparticle,cunningham2023qs}. The remaining excess absorption, along with the scatter between measurements on samples prepared in different ways~\cite{johnson1972optical,babar2015optical}, limits the accuracy achievable with RPA even when the band structure is accurate.

\section{Conclusions}
\label{conclusions}
We have benchmarked PBE and QS$GW$ for the dielectric functions and reflectivities of 15 elemental metals, and the colors of the noble metals, within the same RPA framework. Quasiparticle self-consistency substantially improves the optical response where the error of semilocal DFT lies in band positions: it corrects the $d$-band positions of Ag and Au, greatly reducing the visible reflectivity error and bringing the calculated color of Au into agreement with experiment, and it brings the plasma edges of Li and Na close to experiment. Where PBE already reproduces the reflectivity, QS$GW$ changes the optical response little. It does not resolve the errors of Cu, whose occupied $3d$ bands it barely moves and whose absorption edge remains too low, or of the metals with $d$ bands at the Fermi level, for which the QS$GW$ quasiparticle widths, except in Ni, are too small to reproduce the measured broadening. For most noble and transition metals, the calculated interband absorption exceeds experiment. Further improvement of metallic optics beyond QS$GW$ therefore requires vertex corrections and scattering processes beyond the $GW$ approximation, with consideration of finite-temperature effects and sample-dependent structural disorder, in particular for the transition metals.

\begin{acknowledgments}
R.~Zhou acknowledges support from the grant for fundamental research of the Next Generation Tatara Co-Creation Centre (NEXTA), established through a Grant-in-aid for the Promotion of Regional Industries and University from the Cabinet Office of Japan.  J.~Jackson acknowledges support under the UK's CCP9 project ``Computational Electronic Structure of Condensed Matter''. R.~C.~Reed acknowledges the Royal Academy of Engineering for funding and support as Research Chair, as well as the CNRS of La R\'{e}publique de France for a Fellow Ambassador position.
\end{acknowledgments}

\section*{Data availability}
The data that support the findings of this article are openly available at Ref.~\cite{zhou2026data}.

\bibliography{references.bib}

\begin{thebibliography}{55}%
\makeatletter
\providecommand \@ifxundefined [1]{%
 \@ifx{#1\undefined}
}%
\providecommand \@ifnum [1]{%
 \ifnum #1\expandafter \@firstoftwo
 \else \expandafter \@secondoftwo
 \fi
}%
\providecommand \@ifx [1]{%
 \ifx #1\expandafter \@firstoftwo
 \else \expandafter \@secondoftwo
 \fi
}%
\providecommand \natexlab [1]{#1}%
\providecommand \enquote  [1]{``#1''}%
\providecommand \bibnamefont  [1]{#1}%
\providecommand \bibfnamefont [1]{#1}%
\providecommand \citenamefont [1]{#1}%
\providecommand \href@noop [0]{\@secondoftwo}%
\providecommand \href [0]{\begingroup \@sanitize@url \@href}%
\providecommand \@href[1]{\@@startlink{#1}\@@href}%
\providecommand \@@href[1]{\endgroup#1\@@endlink}%
\providecommand \@sanitize@url [0]{\catcode `\\12\catcode `\$12\catcode
  `\&12\catcode `\#12\catcode `\^12\catcode `\_12\catcode `\%12\relax}%
\providecommand \@@startlink[1]{}%
\providecommand \@@endlink[0]{}%
\providecommand \url  [0]{\begingroup\@sanitize@url \@url }%
\providecommand \@url [1]{\endgroup\@href {#1}{\urlprefix }}%
\providecommand \urlprefix  [0]{URL }%
\providecommand \Eprint [0]{\href }%
\providecommand \doibase [0]{https://doi.org/}%
\providecommand \selectlanguage [0]{\@gobble}%
\providecommand \bibinfo  [0]{\@secondoftwo}%
\providecommand \bibfield  [0]{\@secondoftwo}%
\providecommand \translation [1]{[#1]}%
\providecommand \BibitemOpen [0]{}%
\providecommand \bibitemStop [0]{}%
\providecommand \bibitemNoStop [0]{.\EOS\space}%
\providecommand \EOS [0]{\spacefactor3000\relax}%
\providecommand \BibitemShut  [1]{\csname bibitem#1\endcsname}%
\let\auto@bib@innerbib\@empty
\bibitem [{\citenamefont {West}\ \emph {et~al.}(2010)\citenamefont {West},
  \citenamefont {Ishii}, \citenamefont {Naik}, \citenamefont {Emani},
  \citenamefont {Shalaev},\ and\ \citenamefont
  {Boltasseva}}]{west2010searching}%
  \BibitemOpen
  \bibfield  {author} {\bibinfo {author} {\bibfnamefont {P.~R.}\ \bibnamefont
  {West}}, \bibinfo {author} {\bibfnamefont {S.}~\bibnamefont {Ishii}},
  \bibinfo {author} {\bibfnamefont {G.~V.}\ \bibnamefont {Naik}}, \bibinfo
  {author} {\bibfnamefont {N.~K.}\ \bibnamefont {Emani}}, \bibinfo {author}
  {\bibfnamefont {V.~M.}\ \bibnamefont {Shalaev}},\ and\ \bibinfo {author}
  {\bibfnamefont {A.}~\bibnamefont {Boltasseva}},\ }\bibfield  {title}
  {\bibinfo {title} {Searching for better plasmonic materials},\ }\href@noop {}
  {\bibfield  {journal} {\bibinfo  {journal} {Laser Photonics Rev.}\ }\textbf
  {\bibinfo {volume} {4}},\ \bibinfo {pages} {795} (\bibinfo {year}
  {2010})}\BibitemShut {NoStop}%
\bibitem [{\citenamefont {Dan}\ \emph {et~al.}(2017)\citenamefont {Dan},
  \citenamefont {Barshilia}, \citenamefont {Chattopadhyay},\ and\ \citenamefont
  {Basu}}]{dan2017solar}%
  \BibitemOpen
  \bibfield  {author} {\bibinfo {author} {\bibfnamefont {A.}~\bibnamefont
  {Dan}}, \bibinfo {author} {\bibfnamefont {H.~C.}\ \bibnamefont {Barshilia}},
  \bibinfo {author} {\bibfnamefont {K.}~\bibnamefont {Chattopadhyay}},\ and\
  \bibinfo {author} {\bibfnamefont {B.}~\bibnamefont {Basu}},\ }\bibfield
  {title} {\bibinfo {title} {Solar energy absorption mediated by surface plasma
  polaritons in spectrally selective dielectric-metal-dielectric coatings: a
  critical review},\ }\href@noop {} {\bibfield  {journal} {\bibinfo  {journal}
  {Renew. Sustain. Energy Rev.}\ }\textbf {\bibinfo {volume} {79}},\ \bibinfo
  {pages} {1050} (\bibinfo {year} {2017})}\BibitemShut {NoStop}%
\bibitem [{\citenamefont {Yun}(2017)}]{yun2017ultrathin}%
  \BibitemOpen
  \bibfield  {author} {\bibinfo {author} {\bibfnamefont {J.}~\bibnamefont
  {Yun}},\ }\bibfield  {title} {\bibinfo {title} {Ultrathin metal films for
  transparent electrodes of flexible optoelectronic devices},\ }\href@noop {}
  {\bibfield  {journal} {\bibinfo  {journal} {Adv. Funct. Mater.}\ }\textbf
  {\bibinfo {volume} {27}},\ \bibinfo {pages} {1606641} (\bibinfo {year}
  {2017})}\BibitemShut {NoStop}%
\bibitem [{\citenamefont {Cretu}\ and\ \citenamefont {van~der
  Lingen}(1999)}]{cretu1999coloured}%
  \BibitemOpen
  \bibfield  {author} {\bibinfo {author} {\bibfnamefont {C.}~\bibnamefont
  {Cretu}}\ and\ \bibinfo {author} {\bibfnamefont {E.}~\bibnamefont {van~der
  Lingen}},\ }\bibfield  {title} {\bibinfo {title} {Coloured gold alloys},\
  }\href@noop {} {\bibfield  {journal} {\bibinfo  {journal} {Gold Bull.}\
  }\textbf {\bibinfo {volume} {32}},\ \bibinfo {pages} {115} (\bibinfo {year}
  {1999})}\BibitemShut {NoStop}%
\bibitem [{\citenamefont {Keast}\ \emph {et~al.}(2011)\citenamefont {Keast},
  \citenamefont {Birt}, \citenamefont {Koch}, \citenamefont {Supansomboon},\
  and\ \citenamefont {Cortie}}]{keast2011role}%
  \BibitemOpen
  \bibfield  {author} {\bibinfo {author} {\bibfnamefont {V.~J.}\ \bibnamefont
  {Keast}}, \bibinfo {author} {\bibfnamefont {K.}~\bibnamefont {Birt}},
  \bibinfo {author} {\bibfnamefont {C.~T.}\ \bibnamefont {Koch}}, \bibinfo
  {author} {\bibfnamefont {S.}~\bibnamefont {Supansomboon}},\ and\ \bibinfo
  {author} {\bibfnamefont {M.~B.}\ \bibnamefont {Cortie}},\ }\bibfield  {title}
  {\bibinfo {title} {The role of plasmons and interband transitions in the
  color of {AuAl$_2$}, {AuIn$_2$}, and {AuGa$_2$}},\ }\href@noop {} {\bibfield
  {journal} {\bibinfo  {journal} {Appl. Phys. Lett.}\ }\textbf {\bibinfo
  {volume} {99}},\ \bibinfo {pages} {111908} (\bibinfo {year}
  {2011})}\BibitemShut {NoStop}%
\bibitem [{\citenamefont {Maksimov}\ \emph {et~al.}(1988)\citenamefont
  {Maksimov}, \citenamefont {Mazin}, \citenamefont {Rashkeev},\ and\
  \citenamefont {Uspenski}}]{maksimov1988first}%
  \BibitemOpen
  \bibfield  {author} {\bibinfo {author} {\bibfnamefont {E.~G.}\ \bibnamefont
  {Maksimov}}, \bibinfo {author} {\bibfnamefont {I.~I.}\ \bibnamefont {Mazin}},
  \bibinfo {author} {\bibfnamefont {S.~N.}\ \bibnamefont {Rashkeev}},\ and\
  \bibinfo {author} {\bibfnamefont {Y.~A.}\ \bibnamefont {Uspenski}},\
  }\bibfield  {title} {\bibinfo {title} {First-principles calculations of the
  optical properties of metals},\ }\href@noop {} {\bibfield  {journal}
  {\bibinfo  {journal} {J. Phys. F: Met. Phys.}\ }\textbf {\bibinfo {volume}
  {18}},\ \bibinfo {pages} {833} (\bibinfo {year} {1988})}\BibitemShut
  {NoStop}%
\bibitem [{\citenamefont {Werner}\ \emph {et~al.}(2009)\citenamefont {Werner},
  \citenamefont {Glantschnig},\ and\ \citenamefont
  {Ambrosch-Draxl}}]{werner2009optical}%
  \BibitemOpen
  \bibfield  {author} {\bibinfo {author} {\bibfnamefont {W.~S.~M.}\
  \bibnamefont {Werner}}, \bibinfo {author} {\bibfnamefont {K.}~\bibnamefont
  {Glantschnig}},\ and\ \bibinfo {author} {\bibfnamefont {C.}~\bibnamefont
  {Ambrosch-Draxl}},\ }\bibfield  {title} {\bibinfo {title} {Optical constants
  and inelastic electron-scattering data for 17 elemental metals},\ }\href@noop
  {} {\bibfield  {journal} {\bibinfo  {journal} {J. Phys. Chem. Ref. Data}\
  }\textbf {\bibinfo {volume} {38}},\ \bibinfo {pages} {1013} (\bibinfo {year}
  {2009})}\BibitemShut {NoStop}%
\bibitem [{\citenamefont {Blaber}\ \emph {et~al.}(2009)\citenamefont {Blaber},
  \citenamefont {Arnold},\ and\ \citenamefont {Ford}}]{blaber2009optical}%
  \BibitemOpen
  \bibfield  {author} {\bibinfo {author} {\bibfnamefont {M.~G.}\ \bibnamefont
  {Blaber}}, \bibinfo {author} {\bibfnamefont {M.~D.}\ \bibnamefont {Arnold}},\
  and\ \bibinfo {author} {\bibfnamefont {M.~J.}\ \bibnamefont {Ford}},\
  }\bibfield  {title} {\bibinfo {title} {Optical properties of intermetallic
  compounds from first principles calculations: a search for the ideal
  plasmonic material},\ }\href@noop {} {\bibfield  {journal} {\bibinfo
  {journal} {J. Phys.: Condens. Matter}\ }\textbf {\bibinfo {volume} {21}},\
  \bibinfo {pages} {144211} (\bibinfo {year} {2009})}\BibitemShut {NoStop}%
\bibitem [{\citenamefont {Keast}\ \emph {et~al.}(2014)\citenamefont {Keast},
  \citenamefont {Barnett},\ and\ \citenamefont {Cortie}}]{keast2014first}%
  \BibitemOpen
  \bibfield  {author} {\bibinfo {author} {\bibfnamefont {V.~J.}\ \bibnamefont
  {Keast}}, \bibinfo {author} {\bibfnamefont {R.~L.}\ \bibnamefont {Barnett}},\
  and\ \bibinfo {author} {\bibfnamefont {M.~B.}\ \bibnamefont {Cortie}},\
  }\bibfield  {title} {\bibinfo {title} {First principles calculations of the
  optical and plasmonic response of {Au} alloys and intermetallic compounds},\
  }\href@noop {} {\bibfield  {journal} {\bibinfo  {journal} {J. Phys.: Condens.
  Matter}\ }\textbf {\bibinfo {volume} {26}},\ \bibinfo {pages} {305501}
  (\bibinfo {year} {2014})}\BibitemShut {NoStop}%
\bibitem [{\citenamefont {Prandini}\ \emph {et~al.}(2019)\citenamefont
  {Prandini}, \citenamefont {Rignanese},\ and\ \citenamefont
  {Marzari}}]{prandini2019photorealistic}%
  \BibitemOpen
  \bibfield  {author} {\bibinfo {author} {\bibfnamefont {G.}~\bibnamefont
  {Prandini}}, \bibinfo {author} {\bibfnamefont {G.-M.}\ \bibnamefont
  {Rignanese}},\ and\ \bibinfo {author} {\bibfnamefont {N.}~\bibnamefont
  {Marzari}},\ }\bibfield  {title} {\bibinfo {title} {Photorealistic modelling
  of metals from first principles},\ }\href@noop {} {\bibfield  {journal}
  {\bibinfo  {journal} {npj Comput. Mater.}\ }\textbf {\bibinfo {volume} {5}},\
  \bibinfo {pages} {129} (\bibinfo {year} {2019})}\BibitemShut {NoStop}%
\bibitem [{\citenamefont {Zhukov}\ \emph {et~al.}(2001)\citenamefont {Zhukov},
  \citenamefont {Aryasetiawan}, \citenamefont {Chulkov}, \citenamefont
  {de~Gurtubay},\ and\ \citenamefont {Echenique}}]{zhukov2001corrected}%
  \BibitemOpen
  \bibfield  {author} {\bibinfo {author} {\bibfnamefont {V.~P.}\ \bibnamefont
  {Zhukov}}, \bibinfo {author} {\bibfnamefont {F.}~\bibnamefont
  {Aryasetiawan}}, \bibinfo {author} {\bibfnamefont {E.~V.}\ \bibnamefont
  {Chulkov}}, \bibinfo {author} {\bibfnamefont {I.~G.}\ \bibnamefont
  {de~Gurtubay}},\ and\ \bibinfo {author} {\bibfnamefont {P.~M.}\ \bibnamefont
  {Echenique}},\ }\bibfield  {title} {\bibinfo {title} {Corrected local-density
  approximation band structures, linear-response dielectric functions, and
  quasiparticle lifetimes in noble metals},\ }\href@noop {} {\bibfield
  {journal} {\bibinfo  {journal} {Phys. Rev. B}\ }\textbf {\bibinfo {volume}
  {64}},\ \bibinfo {pages} {195122} (\bibinfo {year} {2001})}\BibitemShut
  {NoStop}%
\bibitem [{\citenamefont {Rangel}\ \emph {et~al.}(2012)\citenamefont {Rangel},
  \citenamefont {Ke{\c{c}}ik}, \citenamefont {Trevisanutto}, \citenamefont
  {Rignanese}, \citenamefont {Van~Swygenhoven},\ and\ \citenamefont
  {Olevano}}]{rangel2012band}%
  \BibitemOpen
  \bibfield  {author} {\bibinfo {author} {\bibfnamefont {T.}~\bibnamefont
  {Rangel}}, \bibinfo {author} {\bibfnamefont {D.}~\bibnamefont {Ke{\c{c}}ik}},
  \bibinfo {author} {\bibfnamefont {P.~E.}\ \bibnamefont {Trevisanutto}},
  \bibinfo {author} {\bibfnamefont {G.-M.}\ \bibnamefont {Rignanese}}, \bibinfo
  {author} {\bibfnamefont {H.}~\bibnamefont {Van~Swygenhoven}},\ and\ \bibinfo
  {author} {\bibfnamefont {V.}~\bibnamefont {Olevano}},\ }\bibfield  {title}
  {\bibinfo {title} {Band structure of gold from many-body perturbation
  theory},\ }\href@noop {} {\bibfield  {journal} {\bibinfo  {journal} {Phys.
  Rev. B}\ }\textbf {\bibinfo {volume} {86}},\ \bibinfo {pages} {125125}
  (\bibinfo {year} {2012})}\BibitemShut {NoStop}%
\bibitem [{\citenamefont {Aryasetiawan}(1992)}]{aryasetiawan1992self}%
  \BibitemOpen
  \bibfield  {author} {\bibinfo {author} {\bibfnamefont {F.}~\bibnamefont
  {Aryasetiawan}},\ }\bibfield  {title} {\bibinfo {title} {Self-energy of
  ferromagnetic nickel in the {$GW$} approximation},\ }\href@noop {} {\bibfield
   {journal} {\bibinfo  {journal} {Phys. Rev. B}\ }\textbf {\bibinfo {volume}
  {46}},\ \bibinfo {pages} {13051} (\bibinfo {year} {1992})}\BibitemShut
  {NoStop}%
\bibitem [{\citenamefont {Hedin}(1965)}]{hedin1965new}%
  \BibitemOpen
  \bibfield  {author} {\bibinfo {author} {\bibfnamefont {L.}~\bibnamefont
  {Hedin}},\ }\bibfield  {title} {\bibinfo {title} {New method for calculating
  the one-particle {Green}'s function with application to the electron-gas
  problem},\ }\href@noop {} {\bibfield  {journal} {\bibinfo  {journal} {Phys.
  Rev.}\ }\textbf {\bibinfo {volume} {139}},\ \bibinfo {pages} {A796} (\bibinfo
  {year} {1965})}\BibitemShut {NoStop}%
\bibitem [{\citenamefont {Onida}\ \emph {et~al.}(2002)\citenamefont {Onida},
  \citenamefont {Reining},\ and\ \citenamefont {Rubio}}]{onida2002electronic}%
  \BibitemOpen
  \bibfield  {author} {\bibinfo {author} {\bibfnamefont {G.}~\bibnamefont
  {Onida}}, \bibinfo {author} {\bibfnamefont {L.}~\bibnamefont {Reining}},\
  and\ \bibinfo {author} {\bibfnamefont {A.}~\bibnamefont {Rubio}},\ }\bibfield
   {title} {\bibinfo {title} {Electronic excitations: density-functional versus
  many-body {Green}'s-function approaches},\ }\href@noop {} {\bibfield
  {journal} {\bibinfo  {journal} {Rev. Mod. Phys.}\ }\textbf {\bibinfo {volume}
  {74}},\ \bibinfo {pages} {601} (\bibinfo {year} {2002})}\BibitemShut
  {NoStop}%
\bibitem [{\citenamefont {Marini}\ \emph {et~al.}(2001)\citenamefont {Marini},
  \citenamefont {Onida},\ and\ \citenamefont
  {Del~Sole}}]{marini2001quasiparticle}%
  \BibitemOpen
  \bibfield  {author} {\bibinfo {author} {\bibfnamefont {A.}~\bibnamefont
  {Marini}}, \bibinfo {author} {\bibfnamefont {G.}~\bibnamefont {Onida}},\ and\
  \bibinfo {author} {\bibfnamefont {R.}~\bibnamefont {Del~Sole}},\ }\bibfield
  {title} {\bibinfo {title} {Quasiparticle electronic structure of copper in
  the {$GW$} approximation},\ }\href@noop {} {\bibfield  {journal} {\bibinfo
  {journal} {Phys. Rev. Lett.}\ }\textbf {\bibinfo {volume} {88}},\ \bibinfo
  {pages} {016403} (\bibinfo {year} {2001})}\BibitemShut {NoStop}%
\bibitem [{\citenamefont {Marini}\ \emph {et~al.}(2002)\citenamefont {Marini},
  \citenamefont {Del~Sole},\ and\ \citenamefont {Onida}}]{marini2002first}%
  \BibitemOpen
  \bibfield  {author} {\bibinfo {author} {\bibfnamefont {A.}~\bibnamefont
  {Marini}}, \bibinfo {author} {\bibfnamefont {R.}~\bibnamefont {Del~Sole}},\
  and\ \bibinfo {author} {\bibfnamefont {G.}~\bibnamefont {Onida}},\ }\bibfield
   {title} {\bibinfo {title} {First-principles calculation of the plasmon
  resonance and of the reflectance spectrum of silver in the {$GW$}
  approximation},\ }\href@noop {} {\bibfield  {journal} {\bibinfo  {journal}
  {Phys. Rev. B}\ }\textbf {\bibinfo {volume} {66}},\ \bibinfo {pages} {115101}
  (\bibinfo {year} {2002})}\BibitemShut {NoStop}%
\bibitem [{\citenamefont {van Schilfgaarde}\ \emph {et~al.}(2006)\citenamefont
  {van Schilfgaarde}, \citenamefont {Kotani},\ and\ \citenamefont
  {Faleev}}]{van2006quasiparticle}%
  \BibitemOpen
  \bibfield  {author} {\bibinfo {author} {\bibfnamefont {M.}~\bibnamefont {van
  Schilfgaarde}}, \bibinfo {author} {\bibfnamefont {T.}~\bibnamefont
  {Kotani}},\ and\ \bibinfo {author} {\bibfnamefont {S.}~\bibnamefont
  {Faleev}},\ }\bibfield  {title} {\bibinfo {title} {Quasiparticle
  self-consistent {$GW$} theory},\ }\href@noop {} {\bibfield  {journal}
  {\bibinfo  {journal} {Phys. Rev. Lett.}\ }\textbf {\bibinfo {volume} {96}},\
  \bibinfo {pages} {226402} (\bibinfo {year} {2006})}\BibitemShut {NoStop}%
\bibitem [{\citenamefont {Kotani}\ \emph {et~al.}(2007)\citenamefont {Kotani},
  \citenamefont {van Schilfgaarde},\ and\ \citenamefont
  {Faleev}}]{kotani2007quasiparticle}%
  \BibitemOpen
  \bibfield  {author} {\bibinfo {author} {\bibfnamefont {T.}~\bibnamefont
  {Kotani}}, \bibinfo {author} {\bibfnamefont {M.}~\bibnamefont {van
  Schilfgaarde}},\ and\ \bibinfo {author} {\bibfnamefont {S.~V.}\ \bibnamefont
  {Faleev}},\ }\bibfield  {title} {\bibinfo {title} {Quasiparticle
  self-consistent {$GW$} method: A basis for the independent-particle
  approximation},\ }\href@noop {} {\bibfield  {journal} {\bibinfo  {journal}
  {Phys. Rev. B}\ }\textbf {\bibinfo {volume} {76}},\ \bibinfo {pages} {165106}
  (\bibinfo {year} {2007})}\BibitemShut {NoStop}%
\bibitem [{\citenamefont {Marzari}\ \emph {et~al.}(2021)\citenamefont
  {Marzari}, \citenamefont {Ferretti},\ and\ \citenamefont
  {Wolverton}}]{marzari2021electronic}%
  \BibitemOpen
  \bibfield  {author} {\bibinfo {author} {\bibfnamefont {N.}~\bibnamefont
  {Marzari}}, \bibinfo {author} {\bibfnamefont {A.}~\bibnamefont {Ferretti}},\
  and\ \bibinfo {author} {\bibfnamefont {C.}~\bibnamefont {Wolverton}},\
  }\bibfield  {title} {\bibinfo {title} {Electronic-structure methods for
  materials design},\ }\href@noop {} {\bibfield  {journal} {\bibinfo  {journal}
  {Nat. Mater.}\ }\textbf {\bibinfo {volume} {20}},\ \bibinfo {pages} {736}
  (\bibinfo {year} {2021})}\BibitemShut {NoStop}%
\bibitem [{\citenamefont {Friedrich}\ \emph {et~al.}(2022)\citenamefont
  {Friedrich}, \citenamefont {Bl{\"u}gel},\ and\ \citenamefont
  {Nabok}}]{friedrich2022quasiparticle}%
  \BibitemOpen
  \bibfield  {author} {\bibinfo {author} {\bibfnamefont {C.}~\bibnamefont
  {Friedrich}}, \bibinfo {author} {\bibfnamefont {S.}~\bibnamefont
  {Bl{\"u}gel}},\ and\ \bibinfo {author} {\bibfnamefont {D.}~\bibnamefont
  {Nabok}},\ }\bibfield  {title} {\bibinfo {title} {Quasiparticle
  self-consistent {$GW$} study of simple metals},\ }\href@noop {} {\bibfield
  {journal} {\bibinfo  {journal} {Nanomaterials}\ }\textbf {\bibinfo {volume}
  {12}},\ \bibinfo {pages} {3660} (\bibinfo {year} {2022})}\BibitemShut
  {NoStop}%
\bibitem [{\citenamefont {Sponza}\ \emph {et~al.}(2017)\citenamefont {Sponza},
  \citenamefont {Pisanti}, \citenamefont {Vishina}, \citenamefont {Pashov},
  \citenamefont {Weber}, \citenamefont {van Schilfgaarde}, \citenamefont
  {Acharya}, \citenamefont {Vidal},\ and\ \citenamefont
  {Kotliar}}]{sponza2017self}%
  \BibitemOpen
  \bibfield  {author} {\bibinfo {author} {\bibfnamefont {L.}~\bibnamefont
  {Sponza}}, \bibinfo {author} {\bibfnamefont {P.}~\bibnamefont {Pisanti}},
  \bibinfo {author} {\bibfnamefont {A.}~\bibnamefont {Vishina}}, \bibinfo
  {author} {\bibfnamefont {D.}~\bibnamefont {Pashov}}, \bibinfo {author}
  {\bibfnamefont {C.}~\bibnamefont {Weber}}, \bibinfo {author} {\bibfnamefont
  {M.}~\bibnamefont {van Schilfgaarde}}, \bibinfo {author} {\bibfnamefont
  {S.}~\bibnamefont {Acharya}}, \bibinfo {author} {\bibfnamefont
  {J.}~\bibnamefont {Vidal}},\ and\ \bibinfo {author} {\bibfnamefont
  {G.}~\bibnamefont {Kotliar}},\ }\bibfield  {title} {\bibinfo {title}
  {Self-energies in itinerant magnets: a focus on {Fe} and {Ni}},\ }\href@noop
  {} {\bibfield  {journal} {\bibinfo  {journal} {Phys. Rev. B}\ }\textbf
  {\bibinfo {volume} {95}},\ \bibinfo {pages} {041112} (\bibinfo {year}
  {2017})}\BibitemShut {NoStop}%
\bibitem [{\citenamefont {Ke{\c{c}}ik}(2013)}]{keccik2013first}%
  \BibitemOpen
  \bibfield  {author} {\bibinfo {author} {\bibfnamefont {D.}~\bibnamefont
  {Ke{\c{c}}ik}},\ }\emph {\bibinfo {title} {First-principles investigation of
  the optical properties of gold and its alloys}},\ \href@noop {} {Ph.D.
  thesis},\ \bibinfo  {school} {EPFL} (\bibinfo {year} {2013})\BibitemShut
  {NoStop}%
\bibitem [{\citenamefont {Orhan}\ and\ \citenamefont
  {O'Regan}(2019)}]{orhan2019plasmonic}%
  \BibitemOpen
  \bibfield  {author} {\bibinfo {author} {\bibfnamefont {O.~K.}\ \bibnamefont
  {Orhan}}\ and\ \bibinfo {author} {\bibfnamefont {D.~D.}\ \bibnamefont
  {O'Regan}},\ }\bibfield  {title} {\bibinfo {title} {Plasmonic performance of
  {Au$_x$Ag$_y$Cu$_{1-x-y}$} alloys from many-body perturbation theory},\
  }\href@noop {} {\bibfield  {journal} {\bibinfo  {journal} {J. Phys.: Condens.
  Matter}\ }\textbf {\bibinfo {volume} {31}},\ \bibinfo {pages} {315901}
  (\bibinfo {year} {2019})}\BibitemShut {NoStop}%
\bibitem [{\citenamefont {Zhang}\ and\ \citenamefont
  {Kioupakis}(2026)}]{zhang2026optical}%
  \BibitemOpen
  \bibfield  {author} {\bibinfo {author} {\bibfnamefont {X.}~\bibnamefont
  {Zhang}}\ and\ \bibinfo {author} {\bibfnamefont {E.}~\bibnamefont
  {Kioupakis}},\ }\bibfield  {title} {\bibinfo {title} {Optical properties of
  {Ag}, {Au}, and {Cu} from first principles},\ }\href@noop {} {\bibfield
  {journal} {\bibinfo  {journal} {arXiv:2608.02968}\ } (\bibinfo {year}
  {2026})}\BibitemShut {NoStop}%
\bibitem [{\citenamefont {Cunningham}\ \emph {et~al.}(2023)\citenamefont
  {Cunningham}, \citenamefont {Gr{\"u}ning}, \citenamefont {Pashov},\ and\
  \citenamefont {van Schilfgaarde}}]{cunningham2023qs}%
  \BibitemOpen
  \bibfield  {author} {\bibinfo {author} {\bibfnamefont {B.}~\bibnamefont
  {Cunningham}}, \bibinfo {author} {\bibfnamefont {M.}~\bibnamefont
  {Gr{\"u}ning}}, \bibinfo {author} {\bibfnamefont {D.}~\bibnamefont
  {Pashov}},\ and\ \bibinfo {author} {\bibfnamefont {M.}~\bibnamefont {van
  Schilfgaarde}},\ }\bibfield  {title} {\bibinfo {title} {{QS$G\hat{W}$}:
  Quasiparticle self-consistent {$GW$} with ladder diagrams in {$W$}},\
  }\href@noop {} {\bibfield  {journal} {\bibinfo  {journal} {Phys. Rev. B}\
  }\textbf {\bibinfo {volume} {108}},\ \bibinfo {pages} {165104} (\bibinfo
  {year} {2023})}\BibitemShut {NoStop}%
\bibitem [{\citenamefont {Pashov}\ \emph {et~al.}(2020)\citenamefont {Pashov},
  \citenamefont {Acharya}, \citenamefont {Lambrecht}, \citenamefont {Jackson},
  \citenamefont {Belashchenko}, \citenamefont {Chantis}, \citenamefont
  {Jamet},\ and\ \citenamefont {van Schilfgaarde}}]{pashov2020questaal}%
  \BibitemOpen
  \bibfield  {author} {\bibinfo {author} {\bibfnamefont {D.}~\bibnamefont
  {Pashov}}, \bibinfo {author} {\bibfnamefont {S.}~\bibnamefont {Acharya}},
  \bibinfo {author} {\bibfnamefont {W.~R.~L.}\ \bibnamefont {Lambrecht}},
  \bibinfo {author} {\bibfnamefont {J.}~\bibnamefont {Jackson}}, \bibinfo
  {author} {\bibfnamefont {K.~D.}\ \bibnamefont {Belashchenko}}, \bibinfo
  {author} {\bibfnamefont {A.}~\bibnamefont {Chantis}}, \bibinfo {author}
  {\bibfnamefont {F.}~\bibnamefont {Jamet}},\ and\ \bibinfo {author}
  {\bibfnamefont {M.}~\bibnamefont {van Schilfgaarde}},\ }\bibfield  {title}
  {\bibinfo {title} {{Questaal}: A package of electronic structure methods
  based on the linear muffin-tin orbital technique},\ }\href@noop {} {\bibfield
   {journal} {\bibinfo  {journal} {Comput. Phys. Commun.}\ }\textbf {\bibinfo
  {volume} {249}},\ \bibinfo {pages} {107065} (\bibinfo {year}
  {2020})}\BibitemShut {NoStop}%
\bibitem [{\citenamefont {Gra{\v{z}}ulis}\ \emph {et~al.}(2009)\citenamefont
  {Gra{\v{z}}ulis}, \citenamefont {Chateigner}, \citenamefont {Downs},
  \citenamefont {Yokochi}, \citenamefont {Quir{\'o}s}, \citenamefont
  {Lutterotti}, \citenamefont {Manakova}, \citenamefont {Butkus}, \citenamefont
  {Moeck},\ and\ \citenamefont {Le~Bail}}]{gravzulis2009crystallography}%
  \BibitemOpen
  \bibfield  {author} {\bibinfo {author} {\bibfnamefont {S.}~\bibnamefont
  {Gra{\v{z}}ulis}}, \bibinfo {author} {\bibfnamefont {D.}~\bibnamefont
  {Chateigner}}, \bibinfo {author} {\bibfnamefont {R.~T.}\ \bibnamefont
  {Downs}}, \bibinfo {author} {\bibfnamefont {A.~F.~T.}\ \bibnamefont
  {Yokochi}}, \bibinfo {author} {\bibfnamefont {M.}~\bibnamefont {Quir{\'o}s}},
  \bibinfo {author} {\bibfnamefont {L.}~\bibnamefont {Lutterotti}}, \bibinfo
  {author} {\bibfnamefont {E.}~\bibnamefont {Manakova}}, \bibinfo {author}
  {\bibfnamefont {J.}~\bibnamefont {Butkus}}, \bibinfo {author} {\bibfnamefont
  {P.}~\bibnamefont {Moeck}},\ and\ \bibinfo {author} {\bibfnamefont
  {A.}~\bibnamefont {Le~Bail}},\ }\bibfield  {title} {\bibinfo {title}
  {{Crystallography Open Database}--an open-access collection of crystal
  structures},\ }\href@noop {} {\bibfield  {journal} {\bibinfo  {journal} {J.
  Appl. Crystallogr.}\ }\textbf {\bibinfo {volume} {42}},\ \bibinfo {pages}
  {726} (\bibinfo {year} {2009})}\BibitemShut {NoStop}%
\bibitem [{\citenamefont {Gra{\v{z}}ulis}\ \emph {et~al.}(2012)\citenamefont
  {Gra{\v{z}}ulis}, \citenamefont {Da{\v{s}}kevi{\v{c}}}, \citenamefont
  {Merkys}, \citenamefont {Chateigner}, \citenamefont {Lutterotti},
  \citenamefont {Quir{\'o}s}, \citenamefont {Serebryanaya}, \citenamefont
  {Moeck}, \citenamefont {Downs},\ and\ \citenamefont
  {Le~Bail}}]{gravzulis2012crystallography}%
  \BibitemOpen
  \bibfield  {author} {\bibinfo {author} {\bibfnamefont {S.}~\bibnamefont
  {Gra{\v{z}}ulis}}, \bibinfo {author} {\bibfnamefont {A.}~\bibnamefont
  {Da{\v{s}}kevi{\v{c}}}}, \bibinfo {author} {\bibfnamefont {A.}~\bibnamefont
  {Merkys}}, \bibinfo {author} {\bibfnamefont {D.}~\bibnamefont {Chateigner}},
  \bibinfo {author} {\bibfnamefont {L.}~\bibnamefont {Lutterotti}}, \bibinfo
  {author} {\bibfnamefont {M.}~\bibnamefont {Quir{\'o}s}}, \bibinfo {author}
  {\bibfnamefont {N.~R.}\ \bibnamefont {Serebryanaya}}, \bibinfo {author}
  {\bibfnamefont {P.}~\bibnamefont {Moeck}}, \bibinfo {author} {\bibfnamefont
  {R.~T.}\ \bibnamefont {Downs}},\ and\ \bibinfo {author} {\bibfnamefont
  {A.}~\bibnamefont {Le~Bail}},\ }\bibfield  {title} {\bibinfo {title}
  {{Crystallography Open Database} ({COD}): an open-access collection of
  crystal structures and platform for world-wide collaboration},\ }\href@noop
  {} {\bibfield  {journal} {\bibinfo  {journal} {Nucleic Acids Res.}\ }\textbf
  {\bibinfo {volume} {40}},\ \bibinfo {pages} {D420} (\bibinfo {year}
  {2012})}\BibitemShut {NoStop}%
\bibitem [{\citenamefont {Wyckoff}(1963)}]{wyckoff1963crystal}%
  \BibitemOpen
  \bibfield  {author} {\bibinfo {author} {\bibfnamefont {R.~W.~G.}\
  \bibnamefont {Wyckoff}},\ }\href@noop {} {\emph {\bibinfo {title} {Crystal
  Structures}}},\ Vol.~\bibinfo {volume} {1}\ (\bibinfo  {publisher}
  {Interscience Publishers},\ \bibinfo {address} {New York},\ \bibinfo {year}
  {1963})\BibitemShut {NoStop}%
\bibitem [{\citenamefont {Liu}(1986)}]{liu1986compression}%
  \BibitemOpen
  \bibfield  {author} {\bibinfo {author} {\bibfnamefont {L.-g.}\ \bibnamefont
  {Liu}},\ }\bibfield  {title} {\bibinfo {title} {Compression and polymorphism
  of potassium to 400 kbar},\ }\href@noop {} {\bibfield  {journal} {\bibinfo
  {journal} {J. Phys. Chem. Solids}\ }\textbf {\bibinfo {volume} {47}},\
  \bibinfo {pages} {1067} (\bibinfo {year} {1986})}\BibitemShut {NoStop}%
\bibitem [{\citenamefont {Weir}\ \emph {et~al.}(1971)\citenamefont {Weir},
  \citenamefont {Piermarini},\ and\ \citenamefont {Block}}]{weir1971crystal}%
  \BibitemOpen
  \bibfield  {author} {\bibinfo {author} {\bibfnamefont {C.~E.}\ \bibnamefont
  {Weir}}, \bibinfo {author} {\bibfnamefont {G.~J.}\ \bibnamefont
  {Piermarini}},\ and\ \bibinfo {author} {\bibfnamefont {S.}~\bibnamefont
  {Block}},\ }\bibfield  {title} {\bibinfo {title} {On the crystal structures
  of {Cs} {II} and {Ga} {II}},\ }\href@noop {} {\bibfield  {journal} {\bibinfo
  {journal} {J. Chem. Phys.}\ }\textbf {\bibinfo {volume} {54}},\ \bibinfo
  {pages} {2768} (\bibinfo {year} {1971})}\BibitemShut {NoStop}%
\bibitem [{\citenamefont {Perdew}\ \emph {et~al.}(1996)\citenamefont {Perdew},
  \citenamefont {Burke},\ and\ \citenamefont
  {Ernzerhof}}]{perdew1996generalized}%
  \BibitemOpen
  \bibfield  {author} {\bibinfo {author} {\bibfnamefont {J.~P.}\ \bibnamefont
  {Perdew}}, \bibinfo {author} {\bibfnamefont {K.}~\bibnamefont {Burke}},\ and\
  \bibinfo {author} {\bibfnamefont {M.}~\bibnamefont {Ernzerhof}},\ }\bibfield
  {title} {\bibinfo {title} {Generalized gradient approximation made simple},\
  }\href@noop {} {\bibfield  {journal} {\bibinfo  {journal} {Phys. Rev. Lett.}\
  }\textbf {\bibinfo {volume} {77}},\ \bibinfo {pages} {3865} (\bibinfo {year}
  {1996})}\BibitemShut {NoStop}%
\bibitem [{\citenamefont {Bl{\"o}chl}\ \emph {et~al.}(1994)\citenamefont
  {Bl{\"o}chl}, \citenamefont {Jepsen},\ and\ \citenamefont
  {Andersen}}]{blochl1994improved}%
  \BibitemOpen
  \bibfield  {author} {\bibinfo {author} {\bibfnamefont {P.~E.}\ \bibnamefont
  {Bl{\"o}chl}}, \bibinfo {author} {\bibfnamefont {O.}~\bibnamefont {Jepsen}},\
  and\ \bibinfo {author} {\bibfnamefont {O.~K.}\ \bibnamefont {Andersen}},\
  }\bibfield  {title} {\bibinfo {title} {Improved tetrahedron method for
  {Brillouin}-zone integrations},\ }\href@noop {} {\bibfield  {journal}
  {\bibinfo  {journal} {Phys. Rev. B}\ }\textbf {\bibinfo {volume} {49}},\
  \bibinfo {pages} {16223} (\bibinfo {year} {1994})}\BibitemShut {NoStop}%
\bibitem [{\citenamefont {Ganose}\ \emph {et~al.}(2018)\citenamefont {Ganose},
  \citenamefont {Jackson},\ and\ \citenamefont {Scanlon}}]{ganose2018sumo}%
  \BibitemOpen
  \bibfield  {author} {\bibinfo {author} {\bibfnamefont {A.~M.}\ \bibnamefont
  {Ganose}}, \bibinfo {author} {\bibfnamefont {A.~J.}\ \bibnamefont
  {Jackson}},\ and\ \bibinfo {author} {\bibfnamefont {D.~O.}\ \bibnamefont
  {Scanlon}},\ }\bibfield  {title} {\bibinfo {title} {sumo: Command-line tools
  for plotting and analysis of periodic \textit{ab initio} calculations},\
  }\href@noop {} {\bibfield  {journal} {\bibinfo  {journal} {J. Open Source
  Softw.}\ }\textbf {\bibinfo {volume} {3}},\ \bibinfo {pages} {717} (\bibinfo
  {year} {2018})}\BibitemShut {NoStop}%
\bibitem [{\citenamefont {Haynes}(2016)}]{haynes2016crc}%
  \BibitemOpen
  \bibfield  {author} {\bibinfo {author} {\bibfnamefont {W.~M.}\ \bibnamefont
  {Haynes}},\ }\href@noop {} {\emph {\bibinfo {title} {{CRC} Handbook of
  Chemistry and Physics}}},\ \bibinfo {edition} {97th}\ ed.\ (\bibinfo
  {publisher} {CRC Press},\ \bibinfo {year} {2016})\BibitemShut {NoStop}%
\bibitem [{\citenamefont {Smith}\ and\ \citenamefont
  {Guild}(1931)}]{smith1931cie}%
  \BibitemOpen
  \bibfield  {author} {\bibinfo {author} {\bibfnamefont {T.}~\bibnamefont
  {Smith}}\ and\ \bibinfo {author} {\bibfnamefont {J.}~\bibnamefont {Guild}},\
  }\bibfield  {title} {\bibinfo {title} {The {CIE} colorimetric standards and
  their use},\ }\href@noop {} {\bibfield  {journal} {\bibinfo  {journal}
  {Trans. Opt. Soc.}\ }\textbf {\bibinfo {volume} {33}},\ \bibinfo {pages} {73}
  (\bibinfo {year} {1931})}\BibitemShut {NoStop}%
\bibitem [{\citenamefont {{International Commission on
  Illumination}}(2019)}]{cie2019d65}%
  \BibitemOpen
  \bibfield  {author} {\bibinfo {author} {\bibnamefont {{International
  Commission on Illumination}}},\ }\href
  {https://doi.org/10.25039/CIE.DS.hjfjmt59} {\emph {\bibinfo {title} {{CIE}
  standard illuminant {D65}}}},\ \bibinfo {type} {Tech. Rep.}\ (\bibinfo
  {institution} {CIE},\ \bibinfo {address} {Vienna, Austria},\ \bibinfo {year}
  {2019})\BibitemShut {NoStop}%
\bibitem [{\citenamefont {Rasigni}\ and\ \citenamefont
  {Rasigni}(1977{\natexlab{a}})}]{rasigni1977optical}%
  \BibitemOpen
  \bibfield  {author} {\bibinfo {author} {\bibfnamefont {M.}~\bibnamefont
  {Rasigni}}\ and\ \bibinfo {author} {\bibfnamefont {G.}~\bibnamefont
  {Rasigni}},\ }\bibfield  {title} {\bibinfo {title} {Optical constants of
  lithium deposits as determined from the {Kramers}--{Kronig} analysis},\
  }\href@noop {} {\bibfield  {journal} {\bibinfo  {journal} {J. Opt. Soc. Am.}\
  }\textbf {\bibinfo {volume} {67}},\ \bibinfo {pages} {54} (\bibinfo {year}
  {1977}{\natexlab{a}})}\BibitemShut {NoStop}%
\bibitem [{\citenamefont {Smith}(1969)}]{smith1969optical}%
  \BibitemOpen
  \bibfield  {author} {\bibinfo {author} {\bibfnamefont {N.~V.}\ \bibnamefont
  {Smith}},\ }\bibfield  {title} {\bibinfo {title} {Optical constants of sodium
  and potassium from 0.5 to 4.0 {eV} by split-beam ellipsometry},\ }\href@noop
  {} {\bibfield  {journal} {\bibinfo  {journal} {Phys. Rev.}\ }\textbf
  {\bibinfo {volume} {183}},\ \bibinfo {pages} {634} (\bibinfo {year}
  {1969})}\BibitemShut {NoStop}%
\bibitem [{\citenamefont {Smith}(1970)}]{smith1970optical}%
  \BibitemOpen
  \bibfield  {author} {\bibinfo {author} {\bibfnamefont {N.~V.}\ \bibnamefont
  {Smith}},\ }\bibfield  {title} {\bibinfo {title} {Optical constants of
  rubidium and cesium from 0.5 to 4.0 {eV}},\ }\href@noop {} {\bibfield
  {journal} {\bibinfo  {journal} {Phys. Rev. B}\ }\textbf {\bibinfo {volume}
  {2}},\ \bibinfo {pages} {2840} (\bibinfo {year} {1970})}\BibitemShut
  {NoStop}%
\bibitem [{\citenamefont {Raki{\'c}}(1995)}]{rakic1995algorithm}%
  \BibitemOpen
  \bibfield  {author} {\bibinfo {author} {\bibfnamefont {A.~D.}\ \bibnamefont
  {Raki{\'c}}},\ }\bibfield  {title} {\bibinfo {title} {Algorithm for the
  determination of intrinsic optical constants of metal films: application to
  aluminum},\ }\href@noop {} {\bibfield  {journal} {\bibinfo  {journal} {Appl.
  Opt.}\ }\textbf {\bibinfo {volume} {34}},\ \bibinfo {pages} {4755} (\bibinfo
  {year} {1995})}\BibitemShut {NoStop}%
\bibitem [{\citenamefont {Raki{\'c}}\ \emph {et~al.}(1998)\citenamefont
  {Raki{\'c}}, \citenamefont {Djuri{\v{s}}i{\'c}}, \citenamefont {Elazar},\
  and\ \citenamefont {Majewski}}]{rakic1998optical}%
  \BibitemOpen
  \bibfield  {author} {\bibinfo {author} {\bibfnamefont {A.~D.}\ \bibnamefont
  {Raki{\'c}}}, \bibinfo {author} {\bibfnamefont {A.~B.}\ \bibnamefont
  {Djuri{\v{s}}i{\'c}}}, \bibinfo {author} {\bibfnamefont {J.~M.}\ \bibnamefont
  {Elazar}},\ and\ \bibinfo {author} {\bibfnamefont {M.~L.}\ \bibnamefont
  {Majewski}},\ }\bibfield  {title} {\bibinfo {title} {Optical properties of
  metallic films for vertical-cavity optoelectronic devices},\ }\href@noop {}
  {\bibfield  {journal} {\bibinfo  {journal} {Appl. Opt.}\ }\textbf {\bibinfo
  {volume} {37}},\ \bibinfo {pages} {5271} (\bibinfo {year}
  {1998})}\BibitemShut {NoStop}%
\bibitem [{\citenamefont {Johnson}\ and\ \citenamefont
  {Christy}(1972)}]{johnson1972optical}%
  \BibitemOpen
  \bibfield  {author} {\bibinfo {author} {\bibfnamefont {P.~B.}\ \bibnamefont
  {Johnson}}\ and\ \bibinfo {author} {\bibfnamefont {R.~W.}\ \bibnamefont
  {Christy}},\ }\bibfield  {title} {\bibinfo {title} {Optical constants of the
  noble metals},\ }\href@noop {} {\bibfield  {journal} {\bibinfo  {journal}
  {Phys. Rev. B}\ }\textbf {\bibinfo {volume} {6}},\ \bibinfo {pages} {4370}
  (\bibinfo {year} {1972})}\BibitemShut {NoStop}%
\bibitem [{\citenamefont {Johnson}\ and\ \citenamefont
  {Christy}(1974)}]{johnson1974optical}%
  \BibitemOpen
  \bibfield  {author} {\bibinfo {author} {\bibfnamefont {P.~B.}\ \bibnamefont
  {Johnson}}\ and\ \bibinfo {author} {\bibfnamefont {R.~W.}\ \bibnamefont
  {Christy}},\ }\bibfield  {title} {\bibinfo {title} {Optical constants of
  transition metals: {Ti}, {V}, {Cr}, {Mn}, {Fe}, {Co}, {Ni}, and {Pd}},\
  }\href@noop {} {\bibfield  {journal} {\bibinfo  {journal} {Phys. Rev. B}\
  }\textbf {\bibinfo {volume} {9}},\ \bibinfo {pages} {5056} (\bibinfo {year}
  {1974})}\BibitemShut {NoStop}%
\bibitem [{\citenamefont {Ordal}\ \emph {et~al.}(1985)\citenamefont {Ordal},
  \citenamefont {Bell}, \citenamefont {Alexander}, \citenamefont {Long},\ and\
  \citenamefont {Querry}}]{ordal1985optical}%
  \BibitemOpen
  \bibfield  {author} {\bibinfo {author} {\bibfnamefont {M.~A.}\ \bibnamefont
  {Ordal}}, \bibinfo {author} {\bibfnamefont {R.~J.}\ \bibnamefont {Bell}},
  \bibinfo {author} {\bibfnamefont {R.~W.}\ \bibnamefont {Alexander},
  \bibfnamefont {Jr.}}, \bibinfo {author} {\bibfnamefont {L.~L.}\ \bibnamefont
  {Long}},\ and\ \bibinfo {author} {\bibfnamefont {M.~R.}\ \bibnamefont
  {Querry}},\ }\bibfield  {title} {\bibinfo {title} {Optical properties of
  fourteen metals in the infrared and far infrared: {Al}, {Co}, {Cu}, {Au},
  {Fe}, {Pb}, {Mo}, {Ni}, {Pd}, {Pt}, {Ag}, {Ti}, {V}, and {W}},\ }\href@noop
  {} {\bibfield  {journal} {\bibinfo  {journal} {Appl. Opt.}\ }\textbf
  {\bibinfo {volume} {24}},\ \bibinfo {pages} {4493} (\bibinfo {year}
  {1985})}\BibitemShut {NoStop}%
\bibitem [{\citenamefont {Hodgson}(1966)}]{hodgson1966optical}%
  \BibitemOpen
  \bibfield  {author} {\bibinfo {author} {\bibfnamefont {J.~N.}\ \bibnamefont
  {Hodgson}},\ }in\ \href@noop {} {\emph {\bibinfo {booktitle} {Optical
  Properties and Electronic Structure of Metals and Alloys: {P}roceedings of
  the {I}nternational {C}olloquium, {P}aris, 13--16 {S}eptember 1965}}},\
  \bibinfo {editor} {edited by\ \bibinfo {editor} {\bibfnamefont
  {F.}~\bibnamefont {Abel{\`e}s}}}\ (\bibinfo  {publisher} {North-Holland},\
  \bibinfo {address} {Amsterdam},\ \bibinfo {year} {1966})\ p.~\bibinfo {pages}
  {60}\BibitemShut {NoStop}%
\bibitem [{\citenamefont {Inagaki}\ \emph {et~al.}(1976)\citenamefont
  {Inagaki}, \citenamefont {Emerson}, \citenamefont {Arakawa},\ and\
  \citenamefont {Williams}}]{inagaki1976optical}%
  \BibitemOpen
  \bibfield  {author} {\bibinfo {author} {\bibfnamefont {T.}~\bibnamefont
  {Inagaki}}, \bibinfo {author} {\bibfnamefont {L.~C.}\ \bibnamefont
  {Emerson}}, \bibinfo {author} {\bibfnamefont {E.~T.}\ \bibnamefont
  {Arakawa}},\ and\ \bibinfo {author} {\bibfnamefont {M.~W.}\ \bibnamefont
  {Williams}},\ }\bibfield  {title} {\bibinfo {title} {Optical properties of
  solid {Na} and {Li} between 0.6 and 3.8 {eV}},\ }\href@noop {} {\bibfield
  {journal} {\bibinfo  {journal} {Phys. Rev. B}\ }\textbf {\bibinfo {volume}
  {13}},\ \bibinfo {pages} {2305} (\bibinfo {year} {1976})}\BibitemShut
  {NoStop}%
\bibitem [{\citenamefont {Ashcroft}(1989)}]{ashcroft1989quantum}%
  \BibitemOpen
  \bibfield  {author} {\bibinfo {author} {\bibfnamefont {N.~W.}\ \bibnamefont
  {Ashcroft}},\ }\bibfield  {title} {\bibinfo {title} {Quantum-solid behavior
  and the electronic structure of the light alkali metals},\ }\href@noop {}
  {\bibfield  {journal} {\bibinfo  {journal} {Phys. Rev. B}\ }\textbf {\bibinfo
  {volume} {39}},\ \bibinfo {pages} {10552} (\bibinfo {year}
  {1989})}\BibitemShut {NoStop}%
\bibitem [{\citenamefont {Rasigni}\ and\ \citenamefont
  {Rasigni}(1977{\natexlab{b}})}]{rasigni1977optical2}%
  \BibitemOpen
  \bibfield  {author} {\bibinfo {author} {\bibfnamefont {M.}~\bibnamefont
  {Rasigni}}\ and\ \bibinfo {author} {\bibfnamefont {G.}~\bibnamefont
  {Rasigni}},\ }\bibfield  {title} {\bibinfo {title} {Optical properties of
  aggregated lithium deposits},\ }\href@noop {} {\bibfield  {journal} {\bibinfo
   {journal} {J. Opt. Soc. Am.}\ }\textbf {\bibinfo {volume} {67}},\ \bibinfo
  {pages} {510} (\bibinfo {year} {1977}{\natexlab{b}})}\BibitemShut {NoStop}%
\bibitem [{\citenamefont {Pogodaeva}\ \emph {et~al.}(2021)\citenamefont
  {Pogodaeva}, \citenamefont {Levchenko}, \citenamefont {Drachev},\ and\
  \citenamefont {Gabitov}}]{pogodaeva2021dielectric}%
  \BibitemOpen
  \bibfield  {author} {\bibinfo {author} {\bibfnamefont {M.~K.}\ \bibnamefont
  {Pogodaeva}}, \bibinfo {author} {\bibfnamefont {S.~V.}\ \bibnamefont
  {Levchenko}}, \bibinfo {author} {\bibfnamefont {V.~P.}\ \bibnamefont
  {Drachev}},\ and\ \bibinfo {author} {\bibfnamefont {I.~R.}\ \bibnamefont
  {Gabitov}},\ }\bibfield  {title} {\bibinfo {title} {Dielectric function of
  six elemental metals},\ }\href@noop {} {\bibfield  {journal} {\bibinfo
  {journal} {J. Phys.: Conf. Ser.}\ }\textbf {\bibinfo {volume} {1890}},\
  \bibinfo {pages} {012008} (\bibinfo {year} {2021})}\BibitemShut {NoStop}%
\bibitem [{\citenamefont {Danan}\ \emph {et~al.}(1968)\citenamefont {Danan},
  \citenamefont {Herr},\ and\ \citenamefont {Meyer}}]{danan1968new}%
  \BibitemOpen
  \bibfield  {author} {\bibinfo {author} {\bibfnamefont {H.}~\bibnamefont
  {Danan}}, \bibinfo {author} {\bibfnamefont {A.}~\bibnamefont {Herr}},\ and\
  \bibinfo {author} {\bibfnamefont {A.~J.~P.}\ \bibnamefont {Meyer}},\
  }\bibfield  {title} {\bibinfo {title} {New determinations of the saturation
  magnetization of nickel and iron},\ }\href@noop {} {\bibfield  {journal}
  {\bibinfo  {journal} {J. Appl. Phys.}\ }\textbf {\bibinfo {volume} {39}},\
  \bibinfo {pages} {669} (\bibinfo {year} {1968})}\BibitemShut {NoStop}%
\bibitem [{\citenamefont {Meyer}\ and\ \citenamefont
  {Asch}(1961)}]{meyer1961experimental}%
  \BibitemOpen
  \bibfield  {author} {\bibinfo {author} {\bibfnamefont {A.~J.~P.}\
  \bibnamefont {Meyer}}\ and\ \bibinfo {author} {\bibfnamefont
  {G.}~\bibnamefont {Asch}},\ }\bibfield  {title} {\bibinfo {title}
  {Experimental $g'$ and $g$ values of {Fe}, {Co}, {Ni}, and their alloys},\
  }\href@noop {} {\bibfield  {journal} {\bibinfo  {journal} {J. Appl. Phys.}\
  }\textbf {\bibinfo {volume} {32}},\ \bibinfo {pages} {S330} (\bibinfo {year}
  {1961})}\BibitemShut {NoStop}%
\bibitem [{\citenamefont {Babar}\ and\ \citenamefont
  {Weaver}(2015)}]{babar2015optical}%
  \BibitemOpen
  \bibfield  {author} {\bibinfo {author} {\bibfnamefont {S.}~\bibnamefont
  {Babar}}\ and\ \bibinfo {author} {\bibfnamefont {J.~H.}\ \bibnamefont
  {Weaver}},\ }\bibfield  {title} {\bibinfo {title} {Optical constants of {Cu},
  {Ag}, and {Au} revisited},\ }\href@noop {} {\bibfield  {journal} {\bibinfo
  {journal} {Appl. Opt.}\ }\textbf {\bibinfo {volume} {54}},\ \bibinfo {pages}
  {477} (\bibinfo {year} {2015})}\BibitemShut {NoStop}%
\bibitem [{\citenamefont {Zhou}\ \emph {et~al.}(2026)\citenamefont {Zhou},
  \citenamefont {Jackson}, \citenamefont {Reed},\ and\ \citenamefont
  {Yates}}]{zhou2026data}%
  \BibitemOpen
  \bibfield  {author} {\bibinfo {author} {\bibfnamefont {R.}~\bibnamefont
  {Zhou}}, \bibinfo {author} {\bibfnamefont {J.}~\bibnamefont {Jackson}},
  \bibinfo {author} {\bibfnamefont {R.~C.}\ \bibnamefont {Reed}},\ and\
  \bibinfo {author} {\bibfnamefont {J.~R.}\ \bibnamefont {Yates}},\ }\href
  {https://doi.org/10.5287/ora-beaz7oojq} {\bibinfo {title} {Data for
  ``{B}enchmarking quasiparticle self-consistent {$GW$} for the optical
  response of elemental metals''}},\ \bibinfo {howpublished} {Oxford University
  Research Archive,
  \href{https://doi.org/10.5287/ora-beaz7oojq}{doi:10.5287/ora-beaz7oojq}}
  (\bibinfo {year} {2026})\BibitemShut {NoStop}%
\end{thebibliography}%

\end{document}